\documentclass[manuscript]{acmart}
\AtBeginDocument{%
  }

\setcopyright{acmlicensed}
\copyrightyear{2026}
\acmYear{2026}
\acmDOI{XXXXXXX.XXXXXXX}
\acmConference[CHI'27]{Accepted}{May 10--14,
  2027}{Pittsburgh, PA}
\acmISBN{978-1-4503-XXXX-X/2018/06}

\usepackage{wrapfig}
\usepackage{xspace}
\usepackage{subcaption}
\usepackage{hyperref}
\usepackage{array}
\usepackage{graphicx} 
\usepackage{multirow}
\usepackage{graphicx}
\usepackage[normalem]{ulem} 
\usepackage{cancel}         
\usepackage{xcolor}
\usepackage{algorithm}
\usepackage{algpseudocode}

\begin{document}

\title{DCL: A Decision Control Layer for Graded Proactive UI Adaptation in VR}

\author{Anish S. Narkar}
\affiliation{%
  \institution{Virginia Tech}
  \city{Blacksburg}
  \state{VA}
  \country{USA}
}
\email{anishnarkar@vt.edu}

\author{G. Nikki Alabanza}
\affiliation{%
  \institution{Virginia Tech}
  \city{Blacksburg}
  \state{VA}
  \country{USA}
}
\email{gnram@vt.edu}

\author{Brendan David-John}
\affiliation{%
  \institution{Virginia Tech}
  \city{Blacksburg}
  \state{VA}
  \country{USA}
}
\email{bmdj@vt.edu}

\renewcommand{\shortauthors}{Narkar et al.}

\begin{abstract}
{In Extended Reality (XR), proactive interfaces reduce the effort of accessing assistive tools, but poorly timed or prominent cues can disrupt task flow. We introduce a Decision Control Layer (DCL) that uses gaze-derived cognitive offloading (CO) likelihood to regulate cue timing and salience through behavior-grounded temporal thresholds and graded surfacing. Across four virtual reality (VR) user studies, we evaluate the contributions of these components. CO-driven timing improved task performance by 11\% over activity recognition alone (Study-1, N=18). The Full DCL improved performance by 16\% and 22\% over fixed thresholds and peripheral-only surfacing, respectively, while reducing peripheral exposure in both comparisons (Study-2, N=14). CO-driven cueing improved performance by 53\% over matched elapsed-time-based cueing at selected settings (Study-3, N=11). Temporal scaling improved document-auditing performance by 39\% over the Unscaled DCL (Study-4, N=12). Together, these findings support translating passively sensed behavioral evidence into temporally calibrated, graded interface actions across structured XR workflows.}
\end{abstract}


\begin{teaserfigure}
    \centering
    \includegraphics[width=\linewidth]{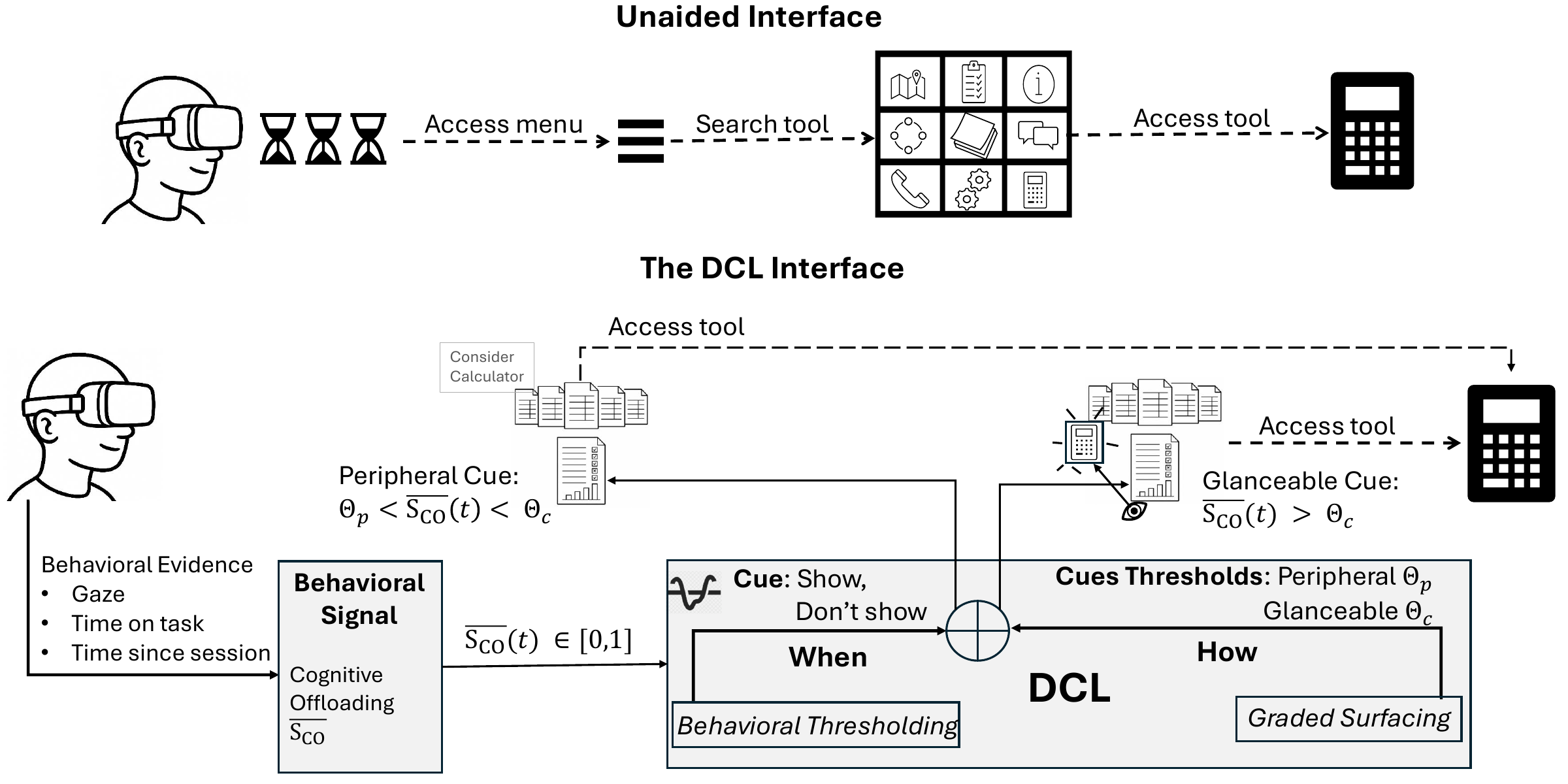}
    \caption{Overview of the proposed pipeline, where dotted arrows indicate participant interactions, while solid arrows indicate system-initiated actions. Gaze- and time-based features are processed by an ML model to estimate cognitive offloading (CO). The four most recent predictions are averaged to obtain a stabilized CO likelihood estimate, $\bar{s}_{\mathrm{CO}}(t)$, that ranges between 0 and 1 and is input to the Decision Control Layer (DCL). The DCL determines \emph{when} to surface assistance using a behavior-grounded temporal threshold and \emph{how} to surface it through graded UI adaptation. The peripheral cue is governed by threshold $\Theta_{p}$, while the central glanceable cue is governed by threshold $\Theta_{c}$. When $\Theta_{p} \leq \overline{s_{\mathrm{CO}}}(t) < \Theta_{c}$, DCL surfaces the peripheral cue. When $\overline{s_{\mathrm{CO}}}(t) \geq \Theta{c}$, it surfaces the central glanceable cue. Graphics were generated with ChatGPT and assembled in PowerPoint.}
  \label{fig:system_illustration}
\end{teaserfigure}
\received{20 February 2007}
\received[revised]{12 March 2009}
\received[accepted]{5 June 2009}

\maketitle
\section{Introduction}
\label{sec:introduction}

Extended Reality (XR) headsets increasingly support applications ranging from everyday productivity to specialized workflows for training, design, and inspection~\cite{ruvimova2023ready,cheng2025augmented,mcgill2020expanding,wentzel2024switchspace}. Many of these activities require users to move between an ongoing task and external resources such as computational tools or task-specific information. For example, a technician restoring a malfunctioning industrial system may need to inspect components, consult diagnostic information, and use measurement or calculation tools while carrying out a sequence of repairs. These resources can reduce effort and help maintain performance as task demands change. Yet users do not always use available tools when they would be beneficial. They may continue with an unaided strategy, overlook a relevant tool, or fail to recognize when externalizing part of the task would reduce cognitive demand~\cite{carroll1987paradox,duncan1996intelligence,boldt2019confidence}. Proactive XR interfaces can help by surfacing visual cues that direct users toward relevant tools~\cite{lindlbauer2019context,yu2022optimizing}. However, surfacing a useful cue introduces its own tradeoff. A cue presented too early may interrupt a user who is performing the task well, while a subtle cue may go unnoticed and a highly salient cue may become distracting~\cite{pu2025assistance,pu2025promemassist,edwards2021eliciting,yu2022optimizing,li2024predicting,rzayev2019notification}. Effective cueing therefore depends not only on identifying useful support, but also on determining \textit{when} that support should appear and \textit{how} saliently it should be presented.

Recent systems have become increasingly capable of identifying what users are doing and what assistance may be relevant. Systems such as SensibleAgent~\cite{lee2025sensible}, ContextAgent~\cite{yang2026contextagent}, and Satori~\cite{li2025satori} combine world-facing cameras, microphones, interaction histories, and user models to infer ongoing activities and generate assistance. These signals provide rich information about the task and surrounding environment. However, knowing that a tool is relevant is different from knowing when a user is likely to act on it. A calculator, for example, may remain relevant throughout an arithmetic task even as the user's likelihood of using it changes. World-facing sensing also introduces privacy concerns. Head-worn cameras and microphones can continuously capture bystanders, documents, displays, private spaces, and conversations, raising concerns around privacy, consent, and social acceptability~\cite{gallardo2023privacy, ohagan2023petar, bhardwaj2024infocus}. Together, these limitations motivate complementary inward-facing or passive signals that capture changes in the user's behavior or cognitive state without continuously observing the surrounding environment. Our work focuses on whether passively sensed behavioral evidence can be used to surface adaptive XR interaction cues.

We explore \textit{cognitive offloading} (CO), the use of external tools or actions to reduce internal cognitive demands~\cite{risko2016cognitive,weis2019problem} as the behavioral signal to drive adaptive cues. CO is useful in this setting because it characterizes behavior in which users shift cognitive work from internal processing to external support. We estimate CO likelihood from gaze data and use its temporal evolution as behavioral evidence about when external tool use becomes more likely. Gaze is particularly suitable for this role because it provides inward-facing behavioral information during normal headset use without requiring continuous capture of the surrounding environment. We study this problem in a closed-world setting in which the current activity and candidate interface actions are known. 
This allows us to focus on the downstream problem of controlling cue timing and salience after an activity and its candidate tools have already been identified. This assumption reflects dedicated XR workflows such as training, inspection, and guided productivity, where the available tools can often be defined in advance even though their presentation must still adapt to the user~\cite{cheng2025augmented,mcgill2020expanding,wentzel2024switchspace}.

We introduce a \textbf{Decision Control Layer} (DCL) that translates this continuously evolving behavioral evidence into cue-surfacing decisions. Rather than treating cue presentation as a single binary decision, the DCL regulates both when a cue appears and how saliently it is presented. First, the DCL derives time-varying surfacing thresholds from observed \emph{time-to-tool-use} behavior. These thresholds require stronger CO evidence earlier in a task and relax as the task unfolds. This grounds cue timing in observed offloading behavior rather than in a fixed classifier decision boundary. Second, the DCL uses graded surfacing to map behavioral evidence to cue salience. Lower levels of evidence can first produce a subtle peripheral cue, while stronger or persistent evidence can escalate to a more salient glanceable cue. This design reflects a basic tradeoff in proactive XR interfaces wherein subtle cues can preserve task focus but may be overlooked, whereas prominent cues are easier to notice but carry greater potential for disruption~\cite{rzayev2019notification,li2024predicting,janaka2022paracentral}. The DCL therefore treats cue surfacing as a control problem in which both timing and salience evolve with the available behavioral evidence.

We evaluate the DCL through {four} component-oriented user studies that examine its behavioral evidence, temporal thresholding, and graded surfacing. User Study~1 isolates the behavioral signal by holding cue modality constant and testing whether gaze-derived CO improves cue timing beyond activity recognition alone. User Study~2 evaluates behavior-grounded temporal thresholding and graded surfacing, examining their effects on task performance, cue acceptance, tool-use timing, and interface exposure. {User Study~3 isolates the contribution of CO evidence by comparing the DCL against elapsed-time-based cueing. It also examines how more permissive surfacing thresholds, which require less behavioral evidence to trigger cues, affect task performance and cue exposure.} User Study~4 examines transfer to a document-auditing workflow with a different task structure and timescale, using temporal scaling to adapt the DCL's threshold progression to the target workflow. Together, these studies examine the utility of passively sensed behavioral evidence for cue timing, the value of graded and temporally calibrated cue surfacing, and the portability of the resulting control policy across task contexts.

In summary, this paper contributes:
\begin{itemize}
\item Empirical evidence that gaze-derived cognitive-offloading likelihood provides useful inward-facing behavioral evidence for regulating the timing of proactive interface cues.

\item A \textbf{Decision Control Layer} that combines behavior-grounded temporal thresholding with graded surfacing to regulate when an available cue should be presented and how salient it should be.

\item Evidence for the cross-task portability of the DCL's temporal surfacing policy, showing that its underlying control logic can be retained while its temporal calibration is adapted to a distinct document-auditing workflow.

\end{itemize}

\section{Background \& Related Work}
\label{sec:related}

\subsection{Proactive Assistance and Graded Surfacing in XR}

XR systems can provide functionality that improves task performance, yet users do not necessarily take advantage of all available tools while completing an ongoing activity. Similar user behavior is documented as the, ``active user paradox'' within contemporary HCI applications. Carroll and Rosson describe a production bias in which users prioritize completing the immediate task rather than learning or adopting more efficient functionality~\cite{carroll1987paradox}. Related research has continued to document feature underuse  and explored ways of exposing useful functionality within the user's existing workflow~\cite{krisler2008training,jacobs2019beyond,cockburn2014supporting}. These findings motivate proactive systems that can bring relevant support to the user's attention without requiring the user to explicitly search for it.

XR is increasingly moving toward proactive assistance through advances in multimodal sensing and LLM-based inferencing frameworks. Such frameworks allow head-worn systems to infer ongoing activities and context without explicit user requests~\cite{lee2025sensible,li2025satori,yang2026contextagent}. SensibleAgent uses visual, audio, and contextual information to determine both \textit{what} assistance to provide and \textit{how} to present it. Its presentation policy selects among visual, audio, or combined modalities based on the current context~\cite{lee2025sensible}. Satori combines a Belief-Desire-Intention model with multimodal LLM and vision-based inference to generate and time step-by-step AR guidance~\cite{li2025satori}. These systems reduce reliance on explicit user requests. However, when assistance is presented visually, an additional tradeoff emerges. Neither system explicitly examines how visual presentation should be regulated to limit attentional cost~\cite{lee2025sensible,li2025satori}. That cost depends on \textit{when} a cue appears, \textit{where} it is placed, and \textit{how} prominently it is presented.

Prior work shows how each of these factors affects the user. Poorly timed visual cues can interrupt ongoing activity~\cite{matthews2007defining,ghosh2018notifivr,chen2022predicting}. Cue placement can also affect intrusiveness and occlusion~\cite{rzayev2019notification,janaka2022paracentral,davari2020occlusion}. Visual prominence introduces a further tradeoff between noticeability and disruption. Peripheral and glanceable presentations can preserve task focus but may be overlooked, whereas more prominent presentations are easier to notice but demand greater attention~\cite{LuGlanceable2020,lu2021evaluating,janaka2022paracentral}. Together, these findings suggest that a single presentation level may not be appropriate throughout an interaction. Low-salience cues can limit disruption when the need for intervention is uncertain, while more salient cues may be justified when stronger intervention is needed. This motivates graded surfacing, where visual assistance begins subtly and escalates as stronger intervention becomes warranted. We focus on two dimensions of this process: \textit{when} assistance should appear and \textit{how} salient it should become. 

\subsection{Behavioral Evidence for Visual Cue Control}
{
Gaze-based adaptive assistance has been extensively explored in non-XR environments.
D'Mello et al.\ use gaze-derived indicators of disengagement to initiate dialogue that redirects learners' attention in an intelligent tutoring system~\cite{dmello2012gaze}.
Lall\'e et al.\ use gaze behavior during reading to dynamically highlight relevant elements in accompanying 
visualizations~\cite{lalle2021gaze}.
Within XR, prior work has leveraged different forms of behavioral 
and contextual evidence to control visual interventions and adaptions.
}
Gebhardt et al.\ use gaze behavior to determine when object labels should appear during visual search~\cite{gebhardt2019learning}. Such gaze behavior primarily reflects visual attention and does not indicate whether additional support would benefit the user. Yu et al.\ instead use target-prediction confidence and intervention costs to optimize suggestion timing~\cite{yu2022optimizing}. This indicates when the system has sufficient evidence about an intended action, but not whether the user is inclined to receive assistance. Chen et al.\ use sensor and contextual features to identify opportune moments for VR notifications~\cite{chen2022predicting}. This can reduce interruption, but an opportune moment does not imply that assistance is needed. Lindlbauer et al.\ combine task, environment, and gaze-derived cognitive-load estimates to adapt the visibility, placement, and level of detail of MR interfaces~\cite{lindlbauer2019context}. Cognitive load reflects current cognitive demand, but that demand can arise from task complexity, distraction, multitasking, or the interface itself. High load therefore does not necessarily imply that adding support will help and may instead motivate reducing interface content~\cite{lindlbauer2019context}. Moreover, reactions to assistance depend on perceived need and on how receiving help affects competence and control~\cite{fisher1982recipient,nadler1986role,deelstra2003receiving}. Together, these limitations motivate complementary evidence that is more closely tied to the user's own tendency to rely on external support.

One such form of evidence is cognitive offloading (CO), the behavior of using external actions or tools to reduce internal cognitive demands~\cite{risko2016cognitive,weis2019problem}. Prior work shows that CO behavior can be modeled from gaze during tool-use tasks in VR~\cite{narkar2026vrmazetoolusage}. We therefore estimate CO likelihood from gaze and use its temporal evolution as evidence of the user's likelihood to rely on external support. Because CO concerns the decision to externalize cognitive effort, this evidence is closely related to the behavior that proactive assistance aims to support. We leverage continuously estimated CO as one behavioral input to evaluate how the DCL can translate user-state evidence into adaptive XR interactions. More broadly, the DCL can operate over other behavioral or contextual signals. Here, CO complements task and contextual evidence with a signal tied to externalizing cognitive effort. Because CO likelihood remains a continuous model prediction, the interface must still determine how different levels of this evidence map to concrete visual actions.

\subsection{From Continuous Evidence to Interface Action}

Predictive models typically produce continuous scores or probabilities for a target behavioral signal, while interfaces must convert these outputs into discrete actions. This requires selecting a decision threshold or operating point. In conventional ML pipelines, deployment thresholds are often selected from validation data using criteria such as F1, precision, or recall and then are held constant during deployment. Gaze-based interaction models commonly follow this pattern. For example, LostInStyle and GazeIntent use  gaze-derived predictions from fixed threshold to infer user activity or interaction intent and translate these predictions into interface responses~\cite{alghofaili2019lost,narkar2024gazeintent}. Fixed thresholds provide a simple mapping from model output to action, but they treat the same prediction score identically throughout an interaction.

For interactive systems, however, the amount of evidence required to justify an action may change as the interaction unfolds. Acting on weak evidence can introduce an unnecessary intervention, while requiring consistently strong evidence can delay useful support. Decision-theoretic work similarly shows that appropriate operating points depend on the costs and conditions associated with a decision~\cite{elkan2001foundations,provost2001robust,vickers2006decision}. A threshold selected only from offline prediction performance may therefore overlook changes in user behavior and interaction context. This motivates decision boundaries that can adapt over time using behavioral or contextual information observed during interaction.

\subsection{Research Gap and Our Approach} 

{Existing proactive systems offer limited mechanisms for adapting 
the evidence required for cue surfacing and the salience of 
visual cues as users' behavior evolves.} This motivates the \textbf{Decision Control Layer} (DCL) which operates after the current activity and available interface actions are known. We use gaze-derived cognitive-offloading likelihood as behavioral evidence of the user's propensity to externalize cognitive effort. Existing work shows that CO behavior can be modeled from gaze during tool-use tasks in VR~\cite{narkar2026vrmazetoolusage}. The DCL uses the temporal evolution of this evidence rather than treating each prediction independently. It grounds time-varying decision thresholds in observed \textit{time-to-action} behavior, allowing the evidence required for intervention to change as the interaction unfolds. The DCL then maps increasing evidence to graded surfacing, beginning with a low-salience peripheral presentation and escalating to a more salient presentation when stronger intervention is warranted. In this way, the DCL separates the selection of relevant assistance from the downstream control of \textit{when} that assistance appears and \textit{how} prominently it is presented.

\section{Behavioral Signal: Cognitive Offloading Model}
\label{sec:co_model}

The DCL uses behavioral signals to control graded UI adaptations. In this work, we use cognitive offloading (CO), i.e., the use of external tools to reduce cognitive effort, as the behavioral signal for the DCL decisions. We model CO from gaze data, but the CO model itself is not a contribution of this paper. We report only the details needed to explain and reproduce the signal used by the DCL. Full preprocessing and model architecture details are provided in the Supplementary Material.

\subsection{Dataset and Environment}
{We train on \emph{VRMazeTools}, a publicly available VR dataset collected in a controlled maze environment to capture tool use across heterogeneous task contexts~\cite{narkar2026vrmazetoolusage}. The dataset comprises approximately six million raw gaze samples from 18 participants, collected using a Meta Quest Pro with integrated eye tracking sampled at 60~Hz. Participants completed up to four trials in a virtual maze developed in Unity, containing 20 doors across four layouts. To progress through the maze, participants unlocked doors by correctly solving two-digit multiplication or substitution-cipher problems while memorizing encountered objects. Each task provided a corresponding offloading tool: a calculator for multiplication, a Caesar's Wheel for cipher decoding, and an inventory list for object memorization. Participants could complete these tasks unaided or voluntarily access the corresponding tools through the default menu or a glanceable cue when available. Tool use was limited to five uses per tool per maze to discourage indiscriminate offloading while preserving participants' autonomy. The dataset recorded 209 tool uses, with a mean participant-level tool-use rate of $25.2 \pm 10.0\%$. The dataset thus captures ongoing task engagement and voluntary transitions into tool use across different cognitive demands.}


\subsection{Offloading Signal Construction}
\label{sec:modeling_signal_construction}

We model CO jointly with activity recognition (ongoing task) because offloading depends on what the user is doing. The same gaze pattern can reflect different internal states across tasks, such as sustained inspection during computation, deliberate retrieval during memorization, or preparation to access a tool. Joint learning helps separate task-specific gaze structure from patterns that more consistently indicate emerging reliance on external support.

Following prior gaze-based modeling for cognitive state and intent estimation in XR~\cite{david2021towards,peacock2021gaze,narkar2024gazeintent}, we preprocess raw gaze samples and derive features for each task segment. We denoise the gaze signal with a Savitzky--Golay filter, remove and interpolate implausible high-velocity samples (>800 deg/s), and normalize features only after the train/test split to avoid leakage. We combine continuous features with event-level features derived from fixation and saccade parsing. Continuous features include gaze displacement, velocity, and acceleration, while event features summarize fixation and saccade statistics commonly used in XR gaze modeling~\cite{david2021towards,peacock2021gaze,narkar2024gazeintent}. We identify fixations and saccades using I-VT~\cite{goldberg,olsen2012identifying} with thresholds of $\leq~30\circ/s$  and  $\geq~70\circ/s$ respectively. We also include two lightweight temporal variables, \emph{time on task} (time spent solving a problem) and \emph{time since session start} (time spent in the maze), to provide task-relevant temporal context. We provide full feature definitions in the Supplementary Material.

{We assign binary CO labels at the task-segment level based on task-relevant tool use. Multiplication and cipher segments begin when the problem appears, whereas memorization segments begin when the object appears. Positive segments end at tool invocation, while negative segments end when the participant submits the correct answer or completes memorization. Each segment also receives an activity label indicating multiplication, cipher decoding, or memorization. We divide each segment into overlapping fixed-length sliding windows that inherit its CO and activity labels, enabling predictions at short intervals (2~s). Before class balancing, the positive-to-negative window ratio was approximately 1:3. We address this imbalance through weighted losses and undersampling during training.}

\subsection{Model Training}
For the CO signal used by the DCL, we use a Transformer-based sequence model operating on windowed gaze and timing features. Each input window contains 130 timesteps with 98 features per timestep. The model projects each timestep into a 128-dimensional latent representation, adds positional encodings, and processes the sequence using a four-layer Transformer encoder with multi-head self-attention. The resulting sequence is aggregated into a window-level representation and passed to lightweight output heads, with the CO head producing a probability of CO using a sigmoid classifier. We train the model using Adam with learning-rate decay and weighted binary cross-entropy~\cite{kingma2014adam}. To address class imbalance, we under sample the majority class within each training fold. We evaluate participant-independent generalization using leave-one-participant-out cross-validation, with the remaining participants divided into training and validation sets in each fold. Preprocessing and model hyperparameters, including filter parameters, window length, and encoder depth, are selected offline using the validation data. Full architectural specifications, hyperparameter settings, and model ablations are provided in the Supplementary Material.

Our model uses a shared sequential backbone with two lightweight output heads for joint prediction. The jointly trained model simultaneously predicts activity and cognitive offloading. Each gaze window is encoded and processed through stacked self-attention layers, after which one head predicts activity and the other predicts CO probability. We adopt a Transformer-based backbone for the final model and compare it against Long Short-Term Memory (LSTM)- ~\cite{hochreiter1997long} and Temporal Convolutional Network (TCN)-based~\cite{lea2017temporal} alternatives during offline development, with comparisons reported in the Supplementary Material.

\subsection{Model Validation}

On the \emph{VRMazeTools} dataset, the joint model achieves balanced performance on both objectives under leave-one-participant-out evaluation (Table~\ref{tab:co_model_validation}). During offline profiling, the uncompressed Transformer-based model required approximately 1.2~s per inference on CPU, compared with approximately 0.2~s for the LSTM- and TCN-based alternatives. We therefore compress the Transformer via knowledge distillation~\cite{hinton2015distilling}. {We selected the KD-LSTM for runtime deployment, balancing predictive performance and on-device inference latency. Further details are provided in the Supplementary Material.}

\begin{table}[]
\caption{Inference timings and F1 scores for CO detection and activity recognition. Knowledge-distilled models\,(KD-LSTM \& KD-TCN) improved the performance of lightweight models while preserving practical on-device inference times for the Meta Quest Pro. Significance markers (*, **, ***) indicate Holm-corrected paired permutation tests on F1 scores ($*<0.05, **<0.01, ***<0.001$).}
\label{tab:co_model_validation}
\begin{tabular}{lcccc}
\hline
Model &
  \begin{tabular}[c]{@{}c@{}}Cognitive Offloading \\ F1 $\uparrow$\end{tabular} &
  \multicolumn{1}{c}{\begin{tabular}[c]{@{}c@{}}Activity Recognition\\ F1 $\uparrow$\end{tabular}} &
  \multicolumn{2}{c}{\begin{tabular}[c]{@{}c@{}}Inference Time \\ sec $\downarrow$\end{tabular}} \\
                                                          &                        &                              & Desktop & On-Device \\ \hline
\textbf{Transformer}                                      & $\mathbf{0.83\pm0.04}$ & $\mathbf{0.85 \pm 0.03}$ & 1.2     & N/A       \\
LSTM (\cite{narkar2024gazeintent})                        & $0.65\pm0.04^{***}$    & $0.68 \pm 0.05^{***}$   & 0.2     & 0.41      \\
TCN (\cite{sendhilnathan2025multimodal})                  & $0.61 \pm 0.05^{***}$  & $0.65 \pm 0.03^{***}$   & 0.2     & 0.45      \\
KD-LSTM                                                   & $0.78\pm0.06^{***}$    & $0.78 \pm 0.04^{***}$   & 0.2     & 0.41      \\
KD-TCN                                                    & $0.69\pm0.05^{***}$    & $0.75 \pm 0.06^{***}$   & 0.2     & 0.45      \\ \hline
\end{tabular}
\end{table}

For the remainder of the paper, we treat the offloading model output as a continuous behavioral estimate rather than a direct trigger. The DCL uses this estimate to determine when and how prominently recommendation cues should be surfaced. {A high predicted CO likelihood indicates a greater propensity to use external support, not necessarily a need for assistance.} This distinction is important because observed offloading behavior is not determined by cognitive demand alone. The \emph{VRMazeTools} dataset authors note that some participants avoided using tools because they felt that offloading could reflect poorly on their intellect while being observed. Such behavior suggests that tool use can reflect social attitudes as well as cognitive state. Prior work similarly shows that offloading varies with metacognitive confidence, task structure, and the cost of external supports~\cite{gilbert2015strategic,cherkaoui2017strategic,risko2016cognitive}. These sources of variability motivate the DCL's subsequent temporal calibration of CO against observed time-to-tool-use and its mapping of this evidence to graded surfacing.
\section{Decision Control Layer}
\label{sec:dcl}

\begin{figure}[H]
    \centering
    \includegraphics[width=0.75\linewidth]{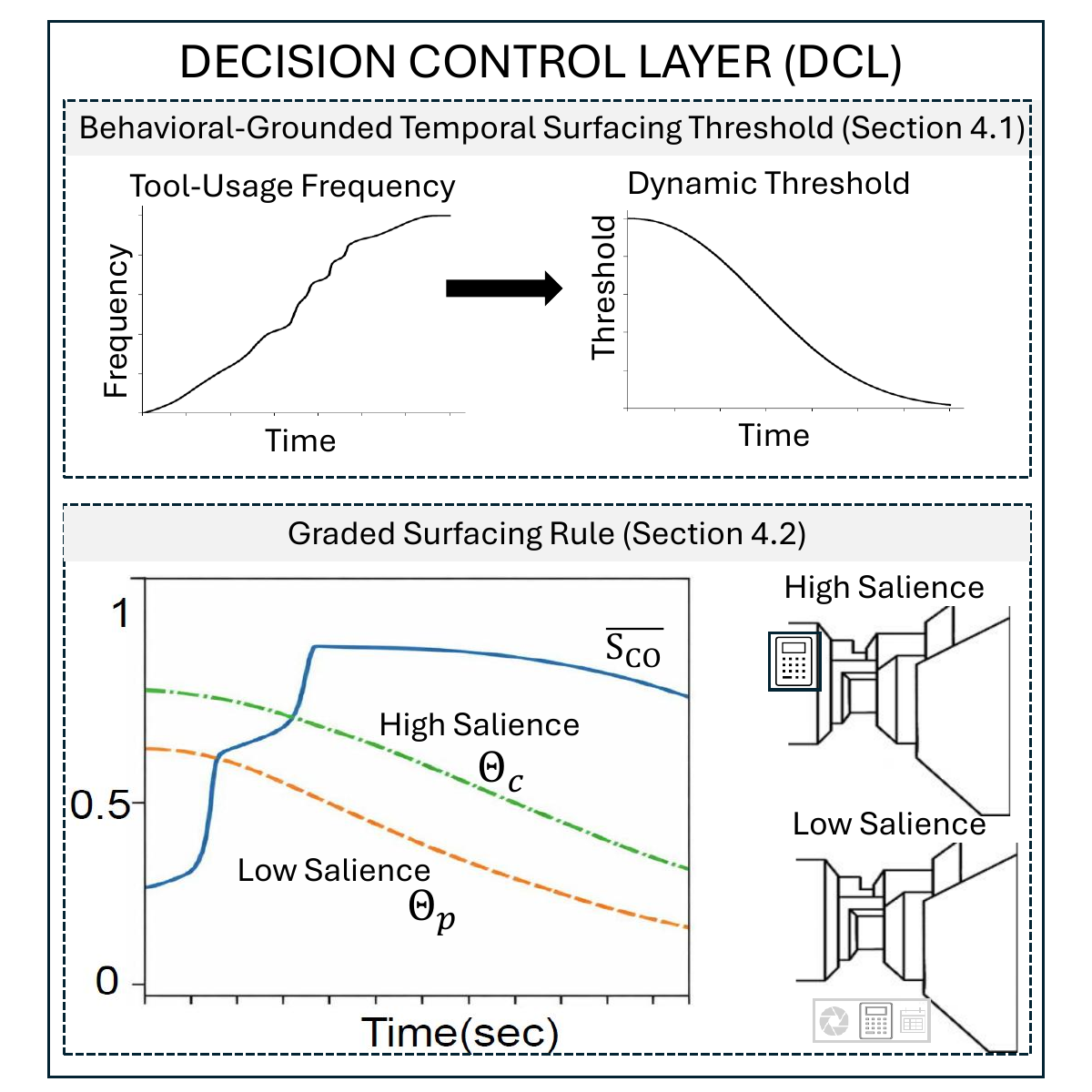}
    \caption{Overview of the Decision Control Layer (DCL). The DCL first derives a behavior-grounded temporal surfacing threshold from observed time-to-tool-use behavior. It then uses CO estimates as a continuous behavioral signal, stabilized by averaging the four most recent predictions to obtain $\overline{s_{\mathrm{CO}}}$. DCL applies a graded surfacing rule that maps this temporally conditioned CO evidence to low salience or high salience UI adaptations using the corresponding thresholds $\Theta_p$ and $\Theta_c$. When $\overline{s_{\mathrm{CO}}}$ surpasses $\Theta_p$, a peripheral cue is surfaced. When it surpasses $\Theta_c$, a central glanceable cue is surfaced.}
\label{fig:dcl_overview}
\end{figure}

CO provides a continuous behavioral signal of users' readiness to externalize support. We propose the DCL as a control layer that uses CO to determine when and how cues should be surfaced. First, it applies a dynamic temporal threshold, derived from time-to-tool-use statistics in the \emph{VRMazeTools} dataset, to vary the CO evidence required as a task unfolds. It then maps this evidence to graded cue presentations with different levels of salience. These two components are described in Sections~\ref{sec:dcl_temporal_threshold} and~\ref{sec:dcl_graded}, respectively. Figure~\ref{fig:dcl_overview} provides an overview of the DCL.

\subsection{Behavior-Grounded Temporal Surfacing Threshold}
\label{sec:dcl_temporal_threshold}

\begin{figure}[t]
    \centering
    \includegraphics[width=0.85\linewidth]{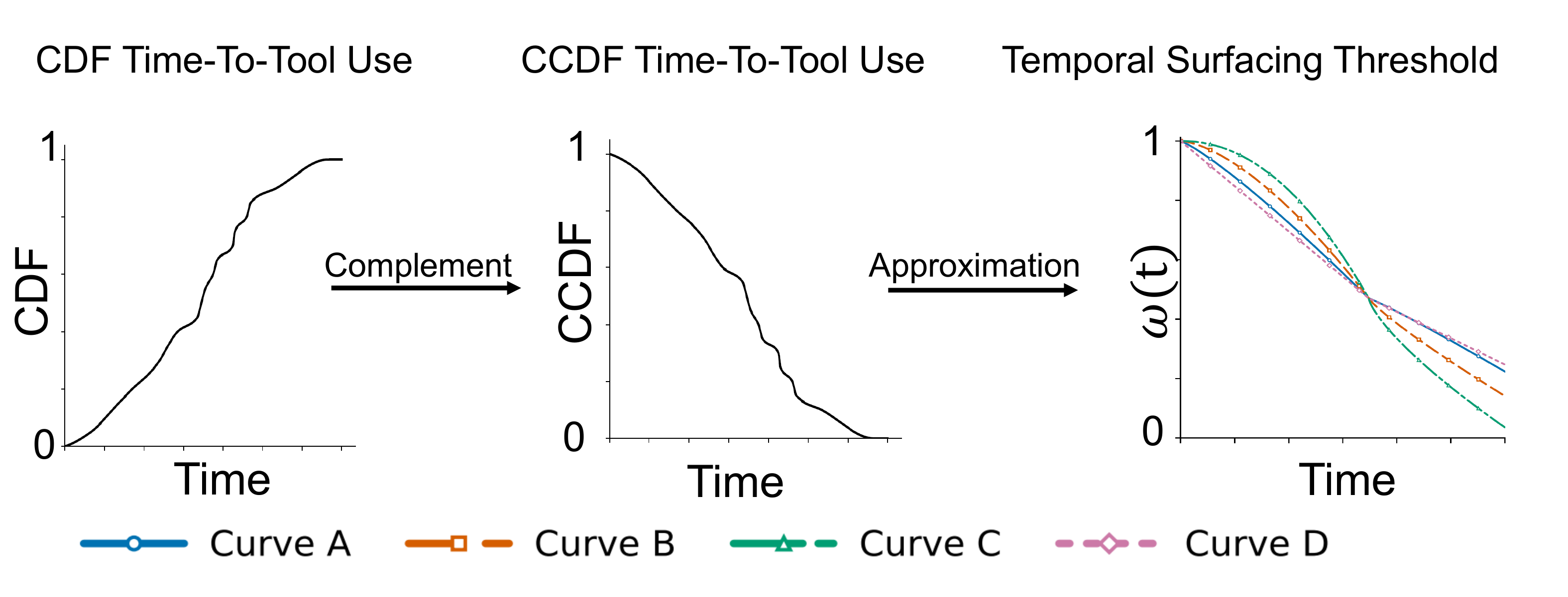}
    \caption{Workflow for calibrating DCL’s temporal surfacing threshold. (Left) Empirical Cumulative Distributive Function (CDF) of time-to-tool-use from observed tool-access latencies. (Middle) Corresponding Complementary CDF (CCDF), $\bar{F}_T(t)=P(T>t)$, capturing the probability that tool use has not yet occurred by time $t$. (c) Weibull survival function fit, $\omega(t)=\exp(-\lambda t^{\rho})$, is the approximation of CCDF used by DCL to determine when CO evidence is sufficient to surface a recommendation.}
    \label{fig:dcl1_workflow}
\end{figure}

A central challenge for the DCL is that the CO model produces a continuous prediction. However, its output alone does not specify an appropriate point for interface intervention. Applying a fixed model threshold (used in conventional ML applications) would impose a predetermined policy that is independent of how users actually progressed through a task. We instead ground the thresholding policy in observed tool-use behavior. Figure~\ref{fig:dcl1_workflow} illustrates the process to generate this thresholding policy.


We first consider the tool usage statistics from the \emph{VRMazeTools} dataset. Let $T$ denote time-to-tool-use, measured from the onset of a task until the participant first accesses the corresponding support tool. Note that time-to-tool-use is the observed duration from task onset until a participant uses a tool from prior data. This differs from time-on-task (Section~\ref{sec:modeling_signal_construction}), which actively captures how long the user has spent on the current task and was included as an input feature alongside gaze behavior in the CO model. 

We estimate the empirical cumulative distribution function (CDF) from the observed time-to-tool-use latencies. The CDF represents the probability that tool use has occurred by time $t$ as follows:

\begin{equation}
F_T(t)=P(T\leq t),
\end{equation}

We then derive the complementary CDF function (CCDF), which describes the probability that users have \emph{not} yet externalized support at that point in the task as follows:

\begin{equation}
\bar{F}_T(t)=P(T>t)=1-F_T(t),
\end{equation}

Early in a task, most users have not yet accessed a tool and may still be attempting the task unaided. The DCL therefore should maintain a stricter criterion for surfacing. As the task progresses and tool use becomes increasingly common, the required evidence can gradually relax. The CCDF of observed tool-use represents this behavior. Thus, the CCDF can be used to determine how the system should relax the threshold for the CO evidence over time.

The next step is to implement the CCDF. For runtime use, we use a smooth Weibull survival function to approximate the empirical CCDF distribution. This function is represented as:

\begin{equation}
\label{eq:dcl_temporal}
\omega(t)=\exp(-\lambda t^{\rho}),
\end{equation}

where $\lambda$ controls the overall rate at which the threshold relaxes and $\rho$ controls its curvature. The resulting $\omega(t)$ serves as the DCL's temporal surfacing policy. This policy uses high threshold values early in the task, requiring stronger CO evidence, whereas progressively lower values permit intervention under weaker evidence later in the task. We therefore calibrate $\lambda$ and $\rho$ to determine an appropriate temporal relaxation profile for the DCL.\newline


\textbf{Calibrating $\lambda$ and $\rho$}
We calibrated $\lambda$ and $\rho$ to define plausible temporal threshold curves based on the empirical CCDF of time-to-tool-use. We first examined the empirical CCDF and identified representative operating points corresponding to earlier, intermediate, and later threshold relaxation. Each operating point specifies the proportion of the initial threshold that remains at a given time, thereby controlling how quickly the threshold decreases as the task unfolds.

For each candidate curve, we selected two anchor points, $(t_1,\omega_1)$ and $(t_2,\omega_2)$, and used them to recover the parameters of the Weibull survival function in Equation~\ref{eq:dcl_temporal}. Rearranging the equation gives

$$
-\ln \omega(t)=\lambda t^\rho,
$$

from which the parameters can be recovered as

$$
\rho =
\frac{
\ln\left(
\frac{-\ln \omega_2}{-\ln \omega_1}
\right)
}{
\ln\left(\frac{t_2}{t_1}\right)
},
\qquad
\lambda =
\frac{-\ln \omega_1}{t_1^\rho}.
$$

For example, the anchor point $(45,\mathrm{s},0.68)$ specifies that $68\%$ of the initial threshold remains after 45 seconds without tool use. Applying this procedure to representative anchor pairs produced four candidate curves with the same smooth, monotonic form but different rates of threshold relaxation. 
{We evaluated these curves 
in an IRB-approved within-subjects exploratory study with eight participants, who completed the maze task under four counterbalanced eight-minute conditions. We measured task performance, perceived recommendation timing and accuracy, and overall preference. Curve~2  ($\lambda=8.06\times10^{-4}$, $\rho=1.62$) yielded the highest mean task performance ($7.0 \pm 1.25$ doors) and received the most favorable overall preference ranking, although the Likert ratings did not differ significantly across curves. We therefore selected Curve~2 ($\lambda=8.06\times10^{-4}$, $\rho=1.62$) as a practical temporal profile for subsequent evaluations rather than a universally optimal configuration. We report further study details in the Supplementary Material.}

\subsection{Mapping to a Graded Surfacing Rule}
\label{sec:dcl_graded}

\begin{figure}[t]
  \centering
  \includegraphics[width=0.9\linewidth]{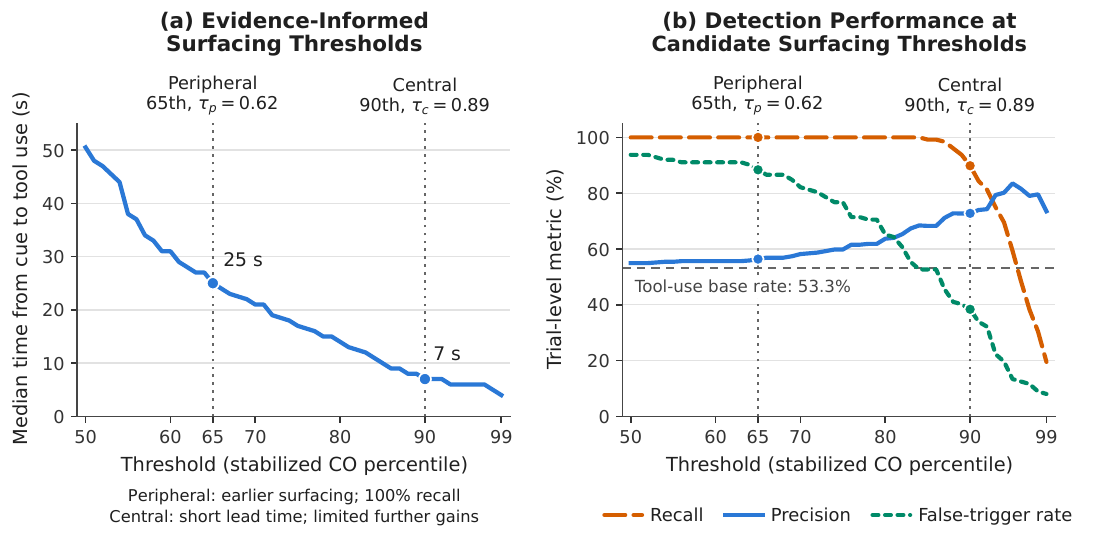}
  \caption{
  Threshold selection for graded cue surfacing using stabilized 
  CO predictions from the held-out test set of each LOOCV fold 
  of VRMazeTools. We varied the fixed surfacing threshold and 
  simulated when a cue would appear before tool use. 
  (a) Median lead time from simulated cue onset to tool use 
  across candidate thresholds. We selected the peripheral 
  threshold at the 65th percentile because it retained 
  100\% recall while providing an earlier lead time 
  (about 25\,s) suitable for low-salience surfacing and 
  possible escalation. We selected the central threshold at 
  the 90th percentile because higher thresholds provided 
  little further reduction in lead time, while this threshold 
  still yielded a short lead time (about 7\,s) appropriate 
  for a more prominent cue. 
  (b) Expected detection performance at the candidate 
  surfacing thresholds in (a), shown as precision 
  (proportion of triggered trials followed by tool use), 
  recall (proportion of tool-use trials that triggered), 
  and false-trigger rate (proportion of no-tool-use trials 
  that triggered). The horizontal dashed line indicates the 
  tool-use base rate (53.3\%). Vertical dotted lines mark the 
  selected peripheral and central thresholds.}
  \label{fig:threshold}
\end{figure}

{
The temporal policy (Section~\ref{sec:dcl_temporal_threshold}) 
regulates how much CO evidence intervention requires over time, 
while graded surfacing determines how assistance is presented.
Following Narkar et al., who used a similar headset and ML model, we average the four most recent CO predictions to reduce short-term fluctuations while maintaining responsiveness to changes in offloading behavior.~\cite{narkar2024gazeintent}.
}

{
The DCL maps this estimate to three states: no cue, 
a \textit{peripheral} cue outside the central field of view, 
or a transient \textit{central} cue within it.
Given its greater potential for interruption, the central cue 
requires a higher base threshold 
($\tau_{\mathrm{p}} < \tau_{\mathrm{c}}$).
The temporal policy modulates both thresholds:
\begin{equation}
    \Theta_{m,k}(t) = \tau_m\,\omega_k(t), 
    \quad m \in \{\mathrm{p}, \mathrm{c}\},
\end{equation}
where $m$ denotes the cue type and $k$ denotes the task.
The DCL surfaces the central cue when 
$\overline{s}_{\mathrm{CO}}(t) \geq \Theta_{\mathrm{c},k}(t)$, 
otherwise the peripheral cue when 
$\overline{s}_{\mathrm{CO}}(t) \geq \Theta_{\mathrm{p},k}(t)$, 
and no cue otherwise.
We evaluate this policy in User Study~2 
(Section~\ref{sec:userstudy_2}).
}

\subsubsection{{Threshold Selection.}}
\label{sec:threshold_selection_sensitivity}
{
Cue salience determines acceptable exposure duration.
Central cues require shorter exposure, whereas peripheral cues tolerate earlier surfacing. Premature surfacing increases unnecessary exposure, while delayed surfacing may adversely affect task performance. We conducted a sensitivity analysis across percentiles of
stabilized CO predictions using held-out KD-LSTM predictions
from each leave-one-out-cross-validation (LOOCV) fold of VRMazeTools (128 tool-use and
112 no-tool-use trials). We varied fixed thresholds without temporal modulation, treating the first threshold crossing within each trial as the simulated cue onset. For each threshold, we computed \textit{lead time} as the median interval between simulated cue onset and actual tool use (Figure~\ref{fig:threshold}a). We also computed trial-level \textit{precision} (proportion of triggered trials involving tool use), \textit{recall} (proportion of tool-use trials that triggered), and \textit{false-trigger rate} (proportion of no-tool-use trials that triggered) (Figure~\ref{fig:threshold}b). For central surfacing, we selected the 90th percentile ($\tau_{\mathrm{c}} = 0.89$), which provided a short lead time (7\,s), high precision, and fewer false triggers while retaining 89.8\% recall. Higher thresholds marginally reduced lead time at the expense of recall which was undesirable. For peripheral surfacing, we tolerated more false triggers given its lower salience, selecting the 65th percentile ($\tau_{\mathrm{p}} = 0.62$) to retain 100\% recall and allow time for escalation (25\,s). User Study~3 (Section~\ref{sec:study2b}) evaluates these choices against more permissive thresholds and
elapsed-time-based cueing.
}






\subsubsection{Task Generalization}
\label{sec:DCL_generalization}

The temporal policy above was derived from tool-use behavior observed in the \emph{VRMazeTools} dataset for the maze task. Directly applying the time axis from the maze task to a different task with a substantially different completion duration could cause the policy to relax too quickly or too slowly. Thus, we need to synchronize the temporal scale of the two tasks while preserving the shape of the behavior-grounded policy.

For a target task $k$, we estimate its typical unaided completion time, $T_k$, and compare it with the corresponding unaided completion time of the source task (maze task), $T_{\mathrm{source}}$. We define the scaling factor $\alpha_k$ to synchronize the new task with the source task as follows:

\begin{equation}
\label{eq:scaling_factor_alpha}
\alpha_k =
\frac{T_k}{T_{\mathrm{source}}}.
\end{equation}

The temporal policy for the target task is then obtained by scaling the time axis of the original function:

\begin{equation}
\label{eq:dcl_scaled_temporal}
\omega_k(t)
=
\omega_{\mathrm{source}}
\left(
\frac{t}{\alpha_k}
\right).
\end{equation}

Thus, a longer target task stretches the temporal policy, whereas a shorter task compresses it. Importantly, this procedure does not relearn the behavioral policy for each task; it retains the shape derived from observed offloading behavior and adjusts only the timescale over which that policy unfolds. We evaluate the utility of this generalization rule in User Study 4 (Section~\ref{sec:userstudy_3}).

\section{User Study 1: CO as a Behavioral Signal}
\label{sec:userstudy_1}

\begin{figure*}[t]
    \centering
    \includegraphics[width=\linewidth]{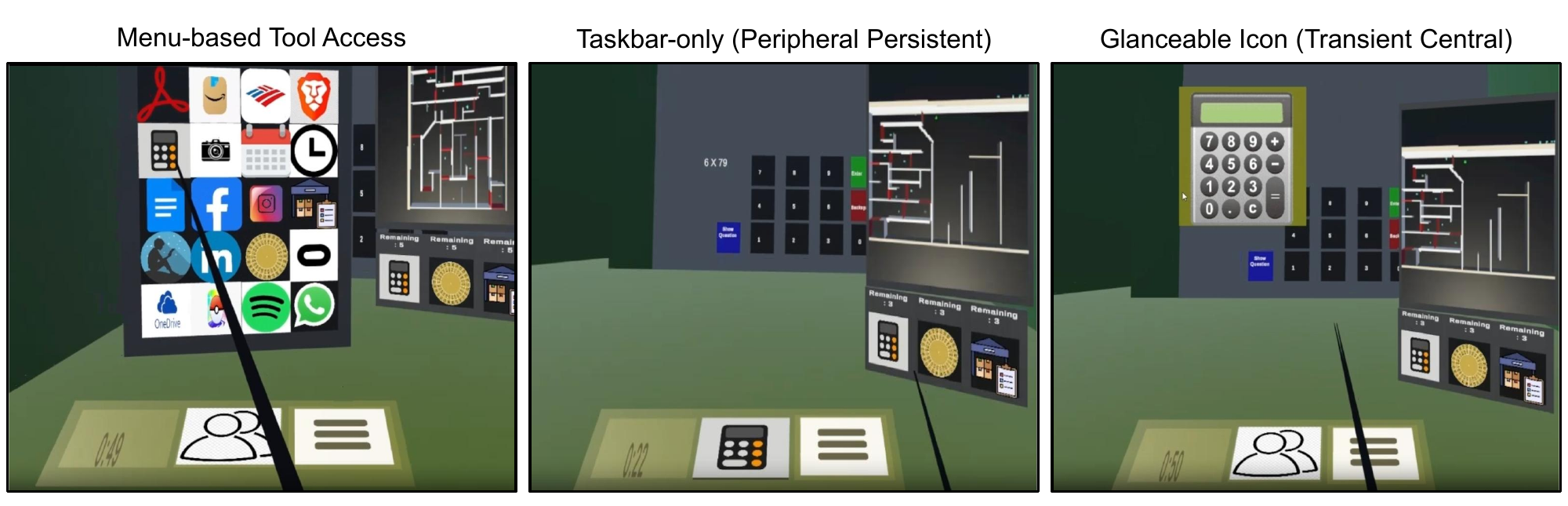}
    \caption{Surfacing methods used in User Study~1 and User Study~2. Left: Menu-Based Tool Access, in which participants manually opened tools through the default menu. Middle: Taskbar-Only surfacing, in which a persistent peripheral taskbar cue remained available with low visual salience; participants access the tool by pointing the hand controller towards icon and selecting it with a button press. {Right: Glanceable Icon surfacing, in which a transient central cue provided greater salience but also greater potential for interruption. Participants could select the icon using either gaze or controller-based raycasting and a button press.}}
    \label{fig:surfacing_methods}
\end{figure*}

\subsection{Study Details}
We evaluated the utility of CO as a behavioral signal by testing whether CO-based surfacing improves cue timing and downstream task outcomes beyond activity recognition alone.

\subsubsection{Conditions.}
We used a within-subjects design with counterbalanced condition order to compare three cue-surfacing strategies. All cues, when present, used the same central glanceable icon to isolate the effect of the behavioral signal.

\begin{itemize}
\item Baseline: No cues were shown. Participants accessed tools manually through the default menu (Figure~\ref{fig:surfacing_methods}, left).

\item \textbf{Activity Recognition-only:} 
{The activity-recognition model determined which tool to recommend, while a fixed temporal schedule determined when to surface its cue, without CO-based gating.}

\item Cognitive Offloading: Cues used joint activity-recognition and cognitive-offloading predictions. A cue was surfaced only when the stabilized CO prediction met or exceeded the time-varying threshold defined by the temporal profile selected in the calibration study.

\end{itemize}

In both adaptive conditions, cues were presented as a central glanceable icon (Figure~\ref{fig:surfacing_methods}, right) corresponding to the tool associated with the current task. Participants could access the tool by looking at the icon and pressing a controller button. In Activity Recognition-only, the first cue appeared 2~s after question onset. If unused, it remained visible for 10~s, disappeared, and reappeared 2~s later. This cycle continued until the tool was used or the trial ended. In Cognitive Offloading, cue surfacing and resurfacing occurred only when the stabilized CO prediction met or exceeded the behavioral threshold. In both adaptive conditions, the cue disappeared when the corresponding tool was used or after 10~s if unused.

\subsubsection{Study Setup and Participants.}
We conducted an IRB-approved study using a Meta Quest Pro and recruited 18 participants (9 male, 9 female; $M_{age}=24\pm3$ years). Each participant received \$20 USD in compensation. We recreated the original data-collection setup in a simplified maze containing ten doors. Participants could access these tools manually through the default menu in all conditions or through the glanceable cue when one was available. Tool use was limited to three uses of each tool per condition to discourage indiscriminate tool use while preserving participants' choice of when to offload. Participants completed the maze under a different cue-surfacing strategy in each condition, with each condition lasting 10 minutes. Before the study, we performed the headset's built-in eye-tracking calibration followed by an in-VR validation routine. We required the average gaze error across nine validation points to remain below $2.5\circ$.

\subsubsection{Procedure}
Participants first completed headset calibration, gaze validation, and an acclimation round. They then performed the maze task under each of the three cue-surfacing strategies. After each condition, participants completed a custom questionnaire assessing cue timing and accuracy. At the end of the study, they ranked the three conditions by overall preference.

\subsubsection{Measures.}

{Our primary timing measure was \emph{matched cue-to-tool-use latency}, defined as the elapsed time between cue-event onset and subsequent use of the corresponding tool. We matched each tool use to the most recent preceding cue event for that tool. Consecutive presentations of the same tool cue without intervening tool use were merged into a single event, with the first presentation defining its onset. Lower latency indicates closer temporal alignment between cue surfacing and tool use. We computed \emph{acceptance rate} as the proportion of individual cue presentations followed by use of the corresponding tool within 10~s of presentation. Unlike latency, acceptance rate treats each presentation as a separate opportunity. We analyzed both measures only for Activity Recognition-only and Cognitive Offloading because Baseline presented no cues. We measured \emph{task performance} as the number of doors successfully opened and collected \emph{subjective rank} as an overall preference judgment across conditions.
}

\subsection{Results}

\begin{figure*}[t]
    \centering
    \includegraphics[width=0.8\linewidth]{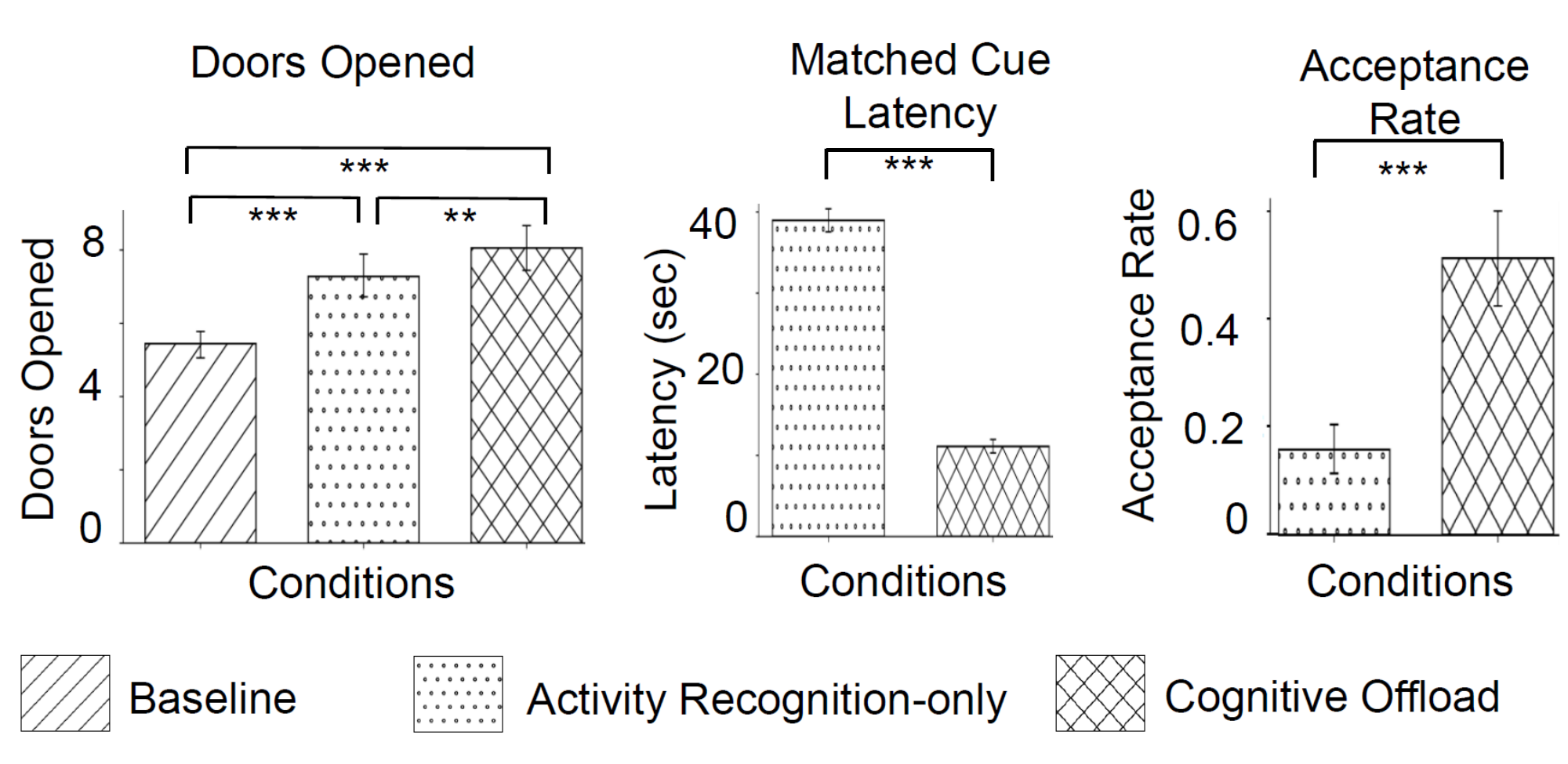}
    \caption{User Study~1 results comparing Baseline, Activity Recognition-only, and Cognitive Offloading. Left: Doors Opened. Middle: Matched Cue-to-Tool-Use Latency. Right: Acceptance Rate. Because Baseline showed no cues, the middle and right panels compare only Activity Recognition-only and Cognitive Offloading. Significance markers denote Holm-corrected pairwise Wilcoxon signed-rank tests ($** p < .01$, $*** p < .001$).}
    \label{fig:userstudy1_results}
\end{figure*}

{Study~1 evaluated whether CO provides useful behavioral evidence for cue timing. Across all four user studies, we computed measures per participant per condition and used these values for statistical comparisons. We excluded participants from analyses where measures were undefined, such as latency without tool use or acceptance rate without cue presentation, but assigned zero cue exposure when no cues appeared. Shapiro-Wilk tests indicated departures from normality, so we used non-parametric analyses. We compared \emph{matched cue-to-tool-use latency} and \emph{acceptance rate} between Cognitive Offloading and Activity Recognition-only using paired Wilcoxon signed-rank tests, excluding Baseline because it presented no cues. We analyzed \emph{task performance} and \emph{subjective rank} across all three conditions using Friedman tests, followed by Holm-corrected Wilcoxon signed-rank tests for significant omnibus effects. All analyses included 18 participants.}

\subsubsection{Temporal Alignment}
Cognitive Offloading produced significantly lower matched cue-to-tool-use latency ($11.11 \pm 1.91$,s) than Activity Recognition-only ($38.97 \pm 3.24$,s; {$W = 0$}, $p<.001$; Figure~\ref{fig:userstudy1_results}). Cognitive Offloading also produced a significantly higher acceptance rate ($0.50 \pm 0.19$) than Activity Recognition-only ($0.16 \pm 0.10$; {$W = 0$}, $p<.001$). These results indicate that CO-based cues were surfaced closer to subsequent tool use and were more often followed by tool use within the cue-display window.

\subsubsection{Task Performance}
Task performance differed significantly across conditions, $\chi^2(2)=32.84$, $p<.001$, Kendall's $W=.91$ (Figure~\ref{fig:userstudy1_results}). Participants opened the most doors with Cognitive Offloading ($8.06 \pm 1.35$), followed by Activity Recognition-only ($7.28 \pm 1.32$) and Baseline ($5.44 \pm 0.78$). Holm-corrected pairwise tests showed that Cognitive Offloading significantly outperformed Activity Recognition-only ($p_{\text{Holm}}=.002$) and Baseline ($p_{\text{Holm}}<.001$). Activity Recognition-only also significantly outperformed Baseline ($p_{\text{Holm}}<.001$).

\subsubsection{Subjective Rank}
Subjective rank differed significantly across conditions, $\chi^2(2)=13.00$, $p=.0015$, Kendall's $W=.361$. Cognitive Offloading received the most favorable mean rank ($1.50 \pm 0.71$), followed by Activity Recognition-only ($1.83 \pm 0.62$) and Baseline ($2.67 \pm 0.69$), where lower ranks indicate greater preference. The difference between Cognitive Offloading and Activity Recognition-only was not significant ($p_{\text{Holm}}=.216$). Both Cognitive Offloading and Activity Recognition-only were ranked significantly more favorably than Baseline ($p_{\text{Holm}}=.022$ for both).

\subsection{Conclusion}
Together, these results support CO as a useful behavioral signal for cue timing. Compared with Activity Recognition-only, Cognitive Offloading significantly reduced cue-to-tool-use latency, significantly increased cue acceptance, and significantly improved task performance. Both adaptive conditions were preferred over Baseline, but Cognitive Offloading did not produce a significant preference advantage over Activity Recognition-only.

\section{User Study 2: Evaluating Graded UI Adaptation}
\label{sec:userstudy_2}

\subsection{Study Design}
We evaluated whether the DCL improves cue-surfacing control relative to a static ML-derived thresholding policy and a single-level surfacing policy. We used two levels of cue salience. The low-salience \emph{peripheral cue} appeared as icon in the taskbar region, while the higher-salience \emph{glanceable cue} appeared centrally in the field of view. {Both cues provided direct access to the corresponding tool. Participants selected the peripheral cue using controller-based raycasting, whereas they could select the central cue using either gaze or controller-based raycasting. Both selection methods required a controller button press.}

\subsubsection{Conditions.}
We used a within-subjects design with counterbalanced condition order and compared four cue-surfacing strategies:

\begin{itemize}
\item Baseline: No cues were surfaced. Participants accessed tools manually through the default menu (Figure~\ref{fig:surfacing_methods}, left).

\item Singular Threshold: Cue surfacing used the behavior-grounded temporal threshold defined in Section~\ref{sec:dcl}. When the stabilized CO prediction met or exceeded the threshold, the peripheral message was surfaced. This condition used only the lower-salience cue and did not escalate to the glanceable cue (Figure~\ref{fig:surfacing_methods}, middle).

\item Static Threshold: Cue surfacing used two fixed thresholds selected from the CO model's validation precision--recall curve. The lower threshold for the peripheral message was 0.54, and the higher threshold for the glanceable cue was 0.79 (Section~\ref{sec:dcl_graded}). This condition used both salience levels, but the thresholds remained fixed over time and did not use behavior-grounded temporal thresholding (Figure~\ref{fig:surfacing_methods}, middle and right).

\item Full DCL: Cue surfacing followed the DCL policy described in Section~\ref{sec:dcl}. It combined behavior-grounded temporal thresholding with graded surfacing across the peripheral message and glanceable cue (Figure~\ref{fig:surfacing_methods}, middle and right).

\end{itemize}

\noindent In the Static Threshold and the Full DCL, the glanceable cue disappeared after 10~s if unused. It could reappear when the stabilized CO prediction later met or exceeded the corresponding threshold. Furthermore, in the Static Threshold and the Full DCL, glanceable cues faded after 10~s if unused and reappeared when later predictions again crossed threshold.

\subsubsection{Participants and Setup.}
We conducted an IRB-approved study with 14 participants (10 male, 4 female; $M_{age}=25 \pm 3$ years) using a Meta Quest Pro. The study used the same immersive task environment as the first user study (Section~\ref{sec:userstudy_1}). Additionally, headset calibration procedure, and in-VR gaze-validation routine was also reused from the first user study (Section~\ref{sec:userstudy_1}).

\subsubsection{Procedure.}
Participants first completed headset calibration, gaze validation, and an acclimation round. They then performed the maze task under four counterbalanced surfacing conditions. After each condition they completed a questionnaire about timing and the salience of the cues. Finally, after the fourth condition, they ranked the four conditions by  preference.

\subsubsection{Measures.}
{As in User Study~1, we computed \emph{acceptance rate} for the adaptive conditions as the proportion of individual cue presentations followed by use of the corresponding tool within 10~s. We measured \emph{taskbar exposure} and \emph{glanceable exposure} as proxies for interface burden, reflecting how long each modality remained visible. We measured \emph{time-to-tool use} as the elapsed time from problem onset until use of the corresponding tool, considering only problems involving tool use. We measured \emph{task performance} as the number of doors opened and collected \emph{subjective rank} as an overall preference judgment across conditions. Together, these measures characterize assistance timing, cue exposure, task performance, and user preference.}

\subsection{Results}

We first assessed distributional assumptions using Shapiro-Wilk tests. The measures were not normally distributed, so we used non-parametric analyses. We analyzed repeated-measures outcomes using Friedman tests. For significant effects, we conducted Holm-corrected Wilcoxon signed-rank tests for pairwise comparisons. We analyzed \emph{acceptance rate} only across the Singular Threshold, the Static Threshold, and the Full DCL because Baseline did not surface cues. We analyzed \emph{glanceable-cue exposure} only for the Static Threshold and the Full DCL using a paired Wilcoxon signed-rank test. {All analyses included 14 participants.}

\begin{figure*}[t]
    \centering
    \includegraphics[width=\linewidth]{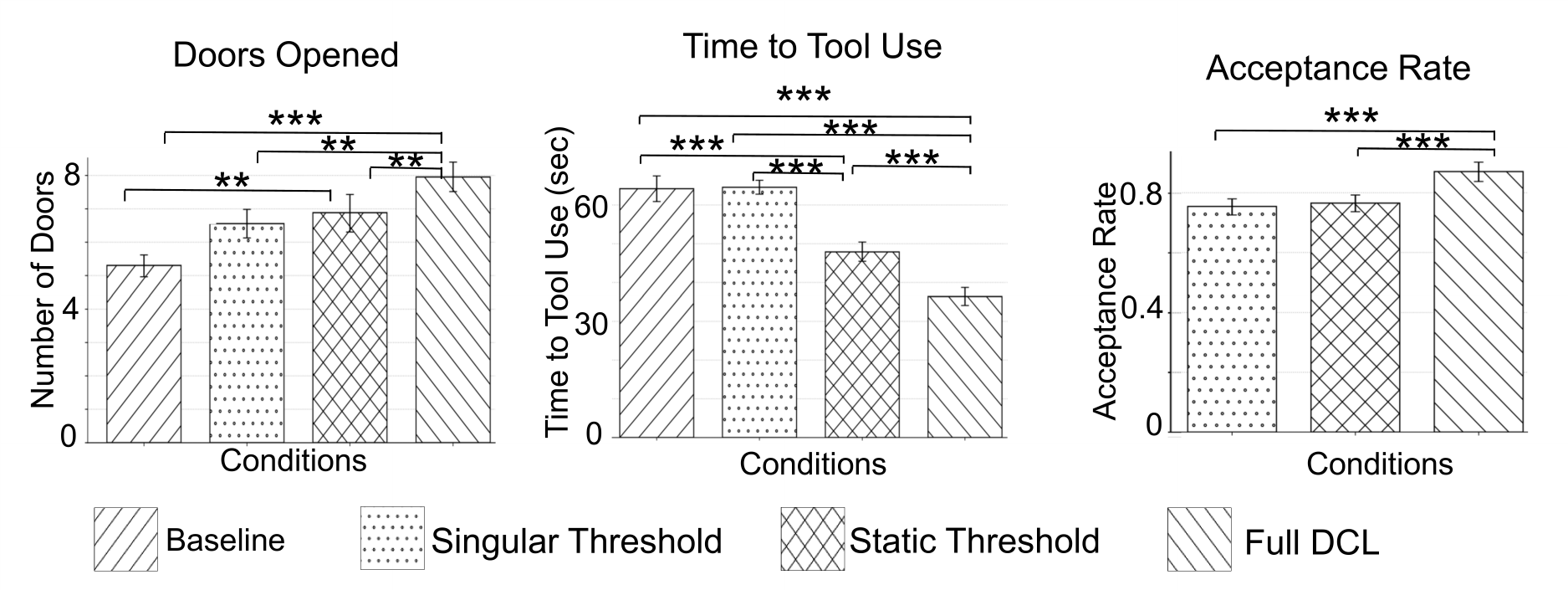}
    \caption{User Study~2 results comparing Baseline, the Singular Threshold, the Static Threshold, and the Full DCL. Left: doors opened. Middle: time to tool use, where lower values indicate earlier tool use. Right: acceptance rate, defined as the proportion of surfaced cues followed by tool use. The Full DCL produced the highest task performance and acceptance rate, and the lowest time to tool use. Significance markers (*, **, ***) indicate Holm-corrected pairwise Wilcoxon tests ($*<0.05$, $**<0.01$, $***<0.001$).}
    \label{fig:userstudy2_results}
\end{figure*}

\subsubsection{Time-to-Tool Use}
Time-to-tool use differed significantly across conditions, $\chi^2(3)=36.09$, $p<.001$, Kendall's $W=.86$ (Figure~\ref{fig:userstudy2_results}). Mean time-to-tool use was lowest in the Full DCL ($36.39 \pm 4.31$,s), followed by the Static Threshold ($47.88 \pm 5.16$,s), the Singular Threshold ($64.57 \pm 3.66$,s), and Baseline ($64.21 \pm 6.47$,s). The Full DCL produced significantly lower time-to-tool use than the Static Threshold, the Singular Threshold, and Baseline (all $p_{\text{Holm}}<.001$). The Static Threshold also produced significantly lower time-to-tool use than the Singular Threshold and Baseline (both $p_{\text{Holm}}<.001$). The Singular Threshold and Baseline did not differ significantly ($p_{\text{Holm}}=.761$).

\subsubsection{Acceptance Rate}
Acceptance rate differed significantly across the three adaptive conditions, $\chi^2(2)=16.71$, $p<.001$, Kendall's $W=.60$ (Figure~\ref{fig:userstudy2_results}). The Full DCL produced the highest acceptance rate ($0.87 \pm 0.07$), followed by the Static Threshold ($0.77 \pm 0.05$) and the Singular Threshold ($0.75 \pm 0.05$). The Full DCL produced a significantly higher acceptance rate than both the Static Threshold and the Singular Threshold (both $p_{\text{Holm}}<.001$). The Static Threshold and that Singular Threshold did not differ significantly ($p_{\text{Holm}}=.296$).

\subsubsection{Cue Exposure}
Peripheral-message exposure differed significantly across the three conditions that surfaced a peripheral message, $\chi^2(2)=22.29$, $p<.001$, Kendall's $W=.80$. The Full DCL produced the lowest peripheral-message exposure ($9.57 \pm 1.60$,s), followed by the Static Threshold ($13.21 \pm 3.32$,s) and the Singular Threshold ($62.63 \pm 3.20$,s). The Full DCL produced significantly lower peripheral-message exposure than the Static Threshold ($p_{\text{Holm}}=.005$) and the Singular Threshold ($p_{\text{Holm}}<.001$). The Static Threshold also produced significantly lower exposure than the Singular Threshold ($p_{\text{Holm}}<.001$).

Glanceable-cue exposure was lower in the Full DCL ($13.74 \pm 8.77$,s) than in the Static Threshold ($17.26 \pm 8.09$,s), but the difference was not significant ($p=.426$). Thus, the Full DCL significantly reduced peripheral-message exposure relative to the Static Threshold without a significant difference in glanceable-cue exposure.

\subsubsection{Task Performance}
Task performance or doors opened differed significantly across conditions, $\chi^2(3)=25.03$, $p<.001$, Kendall's $W=.60$ (Figure~\ref{fig:userstudy2_results}). Participants opened the most doors with the Full DCL ($7.93 \pm 0.88$), followed by the Static Threshold ($6.86 \pm 1.10$), the Singular Threshold ($6.50 \pm 0.84$), and Baseline ($5.29 \pm 0.68$). The Full DCL significantly outperformed the Static Threshold ($p_{\text{Holm}}=.007$), the Singular Threshold ($p_{\text{Holm}}=.004$), and Baseline ($p_{\text{Holm}}<.001$). The Static Threshold ($p_{\text{Holm}}=.007$) and the Singular Threshold ($p_{\text{Holm}}=.005$) also significantly outperformed Baseline. The Static Threshold and the Singular Threshold did not differ significantly ($p_{\text{Holm}}=.463$).

\subsubsection{Subjective Rank}
Subjective rank differed significantly across conditions, $\chi^2(3)=29.06$, $p<.001$, Kendall's $W=.69$, where lower values indicate greater preference. The Full DCL received the most favorable mean rank ($1.43 \pm 0.51$), followed by the Static Threshold ($2.00 \pm 0.78$), the Singular Threshold ($2.64 \pm 0.84$), and Baseline ($3.93 \pm 0.27$). The Full DCL was ranked significantly more favorably than the Singular Threshold ($p_{\text{Holm}}=.015$) and Baseline ($p_{\text{Holm}}=.004$). Its rank did not differ significantly from the Static Threshold ($p_{\text{Holm}}=.145$). The Static Threshold ($p_{\text{Holm}}=.004$) and the Singular Threshold ($p_{\text{Holm}}=.008$) were also ranked significantly more favorably than Baseline.

\subsection{Conclusion}
{
Together, these results support the DCL's temporal thresholding and graded surfacing in the maze task.
Compared with both the Static and Singular Threshold conditions, the Full DCL significantly reduced time to tool use and peripheral-message exposure while increasing acceptance and task performance.
Participants also ranked the Full DCL more favorably than the Singular Threshold.
Neither glanceable-cue exposure nor subjective rank differed significantly between the Full DCL and the Static Threshold.
However, since all adaptive conditions relied on CO evidence and the DCL's thresholds also relax with elapsed time, the observed benefits could stem from temporal scheduling alone.
Furthermore, although we selected the base thresholds through offline analysis, their suitability relative to alternative thresholds remained untested during interaction.
User Study~3 addresses both limitations.
}

\section{User Study 3: Isolating Cognitive Offloading and False Positives}
\label{sec:study2b}
{
User Study~2 did not establish whether CO evidence contributes to performance gains beyond elapsed-time-based cueing. To address this question, we compared the DCL with a elapsed-time-based policy that surfaces cues at fixed times. We also evaluated a more permissive threshold pair to examine the impact of increased false triggers.
}

\subsection{{Method \& Conditions}}
{
In an IRB-approved study, 11 new participants (7 male, 4 female; $M_{\mathrm{age}} = 20.5 \pm 0.8$ years) completed the maze task from User Study~2 in four counterbalanced 8-minute blocks, one per condition. Participants could use each tool up to three times per condition.
\begin{itemize}
    \item \textbf{C1, Static Time (Selected):} The system 
    surfaced peripheral and central cues 40\,s and 63\,s 
    after problem onset, respectively. These surfacing times are the median simulated cue-onset times for the selected threshold pairs from the sensitivity analysis (Section ~\ref{sec:threshold_selection_sensitivity}).
    \item \textbf{C2, Static Time (Permissive):} The system 
    used a elapsed-time schedule (28\,s and 52\,s) to match surfacing thresholds from C4.
    \item \textbf{C3, DCL (Selected):} The DCL used our 
    selected thresholds ($\tau_p = 0.62$, $\tau_c = 0.89$; 
    Section~\ref{sec:dcl_graded}).
    \item \textbf{C4, DCL (Permissive):} The DCL used the 
    50th- and 75th-percentile thresholds 
    ($\tau_p = 0.43$, $\tau_c = 0.78$). These thresholds 
    retain 100\% recall in the sensitivity analysis but 
    approximately double the central false-trigger rate 
    (38.4\% to 76.8\%).
\end{itemize}
}

\subsection{{Metrics}}
{
We measured task performance as the number of doors opened, total tool usage, and peripheral 
and central cue exposure, as in User Study~2.
We further categorized tool uses according to their association with peripheral cues, central cues, or neither.
We computed the number and proportion of cue-associated tool uses for each participant in each condition.
While cue-associated tool usage characterizes the uptake of 
assistance, task performance characterizes its downstream 
effectiveness. We used C3 as our reference condition because it employs the thresholds identified through the sensitivity analysis. We compared each condition against C3 to examine the effects of removing CO evidence, changing thresholds, or both.
}

\subsection{{Results}}
\begin{table}[t]
  \caption{{
  User Study~3 results (mean $\pm$ SD, $N=11$) 
comparing elapsed-time-based cueing and the DCL under 
selected and permissive configurations. The selected DCL 
(C3) achieved the highest mean task performance (bold) 
and number of cue-associated tool uses, while the 
permissive DCL (C4) produced the greatest mean cue exposure.}}
  \label{tab:study2b_results}
  \begin{tabular}{lcccc}
    \toprule
    Metric &
    \shortstack{Static Time\\(Selected, C1)} &
    \shortstack{Static Time\\(Permissive, C2)} &
    \shortstack{DCL\\(Selected, C3)} &
    \shortstack{DCL\\(Permissive, C4)} \\
    \midrule
    Task performance (doors opened) &
    $5.64 \pm 2.34$ &
    $8.09 \pm 1.97$ &
    $\mathbf{8.64 \pm 1.21}$ &
    $7.00 \pm 2.00$ \\
    Total tool uses
      & $3.27 \pm 1.01$
      & $4.55 \pm 1.13$
      & $4.82 \pm 0.87$
      & $4.27 \pm 1.10$ \\
    Cue-associated tool uses
      & $1.09 \pm 0.70$
      & $1.73 \pm 1.27$
      & $3.82 \pm 1.25$
      & $3.64 \pm 1.43$ \\
    Peripheral-associated tool uses
      & $0.91 \pm 0.70$
      & $1.18 \pm 1.17$
      & $1.73 \pm 0.65$
      & $1.82 \pm 0.60$ \\
    Central-associated tool uses
      & $0.18 \pm 0.40$
      & $0.55 \pm 0.69$
      & $2.09 \pm 0.94$
      & $1.82 \pm 1.08$ \\
    No-cue tool uses
      & $2.18 \pm 1.25$
      & $2.82 \pm 1.33$
      & $1.00 \pm 1.00$
      & $0.64 \pm 0.81$ \\
    Cue-associated tool uses (\%)
      & $36.36 \pm 19.46$
      & $37.58 \pm 25.39$
      & $78.94 \pm 19.92$
      & $82.27 \pm 23.71$ \\
    Peripheral cue exposure (s)
      & $24.62 \pm 24.36$
      & $29.16 \pm 22.09$
      & $21.43 \pm 16.61$
      & $37.54 \pm 20.28$ \\
    Central cue exposure (s)
      & $1.60 \pm 3.70$
      & $8.80 \pm 6.20$
      & $3.60 \pm 0.96$
      & $10.07 \pm 8.04$ \\
    \bottomrule
  \end{tabular}
\end{table}

{
Shapiro-Wilk tests indicated departures from normality.
We therefore used Friedman tests followed by Holm-corrected 
exact Wilcoxon signed-rank tests for significant omnibus effects.
Table~\ref{tab:study2b_results} summarizes the results. All analyses included 11 participants.}

\paragraph{{Comparison with Elapsed-Time-Based Cueing.}}
{
Task performance ($\chi^2(3)=15.03$, $p=.002$, Kendall's 
$W=.46$), total tool usage ($\chi^2(3)=12.10$, $p=.007$, 
$W=.37$), and cue-associated tool usage ($\chi^2(3)=19.51$, 
$p<.001$, $W=.59$) differed significantly across conditions.
Compared with C1, participants opened significantly more 
doors ($p_{\mathrm{Holm}}=.012$), used tools more frequently 
($p_{\mathrm{Holm}}=.023$), and recorded more cue-associated 
tool uses ($p_{\mathrm{Holm}}=.003$) under C3.
C3 also yielded significantly more cue-associated tool uses 
than C2 ($p_{\mathrm{Holm}}=.008$), although task performance 
did not differ significantly ($p_{\mathrm{Holm}}=.508$).
}

\paragraph{{Comparison of Surfacing Thresholds.}}
{
Compared with C3, C4 yielded lower mean task performance 
(7.00 vs.\ 8.64) and fewer cue-associated tool uses 
(3.64 vs.\ 3.82), although neither difference was significant 
($p_{\mathrm{Holm}}=.100$ and $.957$, respectively).
Peripheral cue exposure did not differ significantly across 
conditions ($\chi^2(3)=3.50$, $p=.321$).
Central cue exposure differed significantly 
($\chi^2(3)=12.03$, $p=.007$, $W=.36$), but no comparison 
with C3 remained significant after correction.
Mean peripheral and central cue exposure under C4 exceeded 
those under C3 by 75.2\% and 179.5\%, respectively.
}

\subsection{{Conclusion}}
{
The improvements in task performance and cue-associated tool usage over matched elapsed-time-based cueing demonstrate the value of incorporating CO evidence into the DCL. More permissive thresholds increased mean cue exposure 
without corresponding gains in task performance or 
cue-associated tool usage. Although these differences were not statistically significant, they suggest that maximizing recall may introduce unnecessary cue exposure without improving assistance effectiveness. These findings provide descriptive support for our threshold selection and highlight the importance of evaluating intervention effectiveness alongside assistance uptake and 
cue exposure. User Study~4 examines the portability of the DCL to a document-auditing task with a different structure and timescale.
}

\section{User Study 4: Evaluating DCL in Generalized Task}
\label{sec:userstudy_3}

\begin{figure*}[t]
    \centering
    \includegraphics[width=\linewidth]{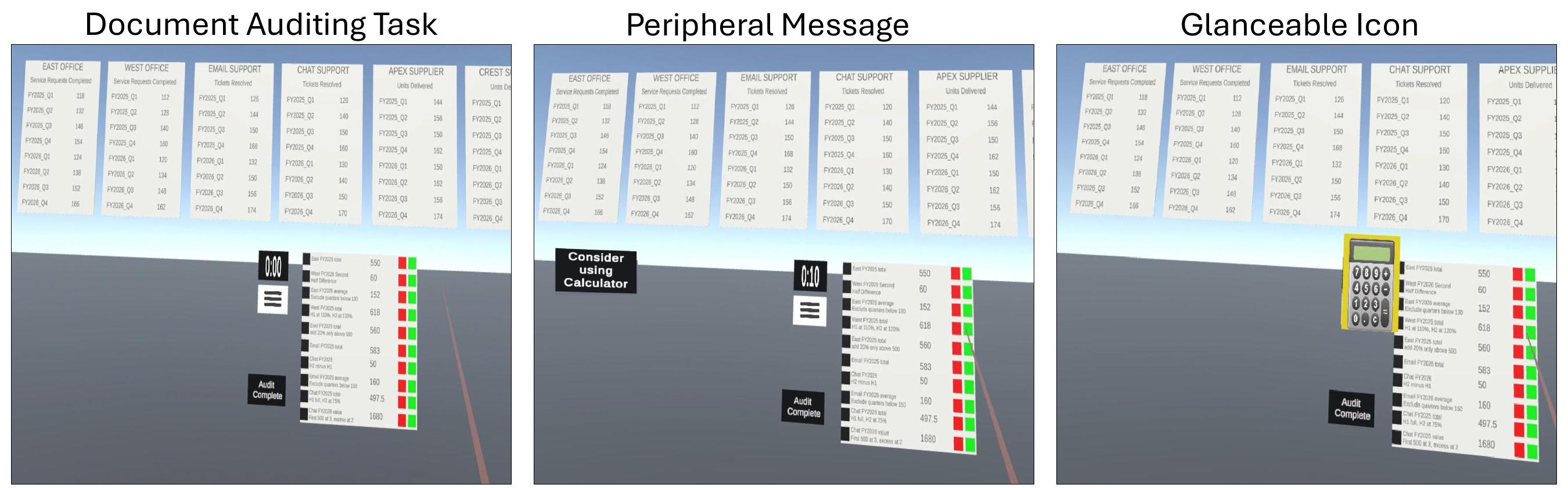}
    \caption{Surfacing methods used in User Study~4. Left: Document Auditing Task, in which participants audit consolidated document based on record documents. {Middle: Peripheral Message, a persistent low-salience cue reminding participants of calculator availability without providing direct tool access.} Right: Glanceable Icon surfacing, in which a transient central cue provided greater salience but also greater potential for interruption; participants access the tool by looking at the icon and selecting it with a button press.}
    \label{fig:doc_audit_env}
\end{figure*}

\subsection{Study Design} 
We evaluated whether DCL's cue-surfacing policy can generalize to a different task. We chose a document-auditing task and evaluated whether scaling the temporal surfacing threshold curve based on the ratio of task durations can enable generalization.

\subsubsection{Task.}
Participants performed a document-auditing task involving two types of documents. Eight record documents (Figure~\ref{fig:doc_audit_env}, upper row) contained values for business metrics, such as sales, production costs, and client requests across two financial years. A separate consolidated document (Figure~\ref{fig:doc_audit_env}, left, bottom row) contained summary values derived from these records. For each field in the consolidated document, participants identified the relevant values in the record documents and performed the required arithmetic operation. They then compared their calculated value with the value shown in the consolidated document. Participants marked the field as accurate using the green button when the values matched and as inaccurate using the red button when they did not.

A calculator was available as an optional offloading tool. The calculator could reduce arithmetic demands but required additional interaction time, so participants chose whether to complete each calculation unaided or use the calculator. The calculator remained manually accessible in all conditions. For this study, we slightly modified the cue design used in Studies~1 and~2. The low-salience \emph{peripheral cue} appeared near the top-left of the participant's field of view as a message nudging the user to consider using the calculator, while the higher-salience \emph{glanceable cue} appeared centrally (Figure~\ref{fig:doc_audit_env}, middle and right). Feedback from the Study~1 and Study~2 indicated that participants primarily treated the peripheral taskbar cue as a reminder rather than as a direct access point. We therefore used the peripheral message only to indicate calculator availability, while the glanceable cue retained direct calculator access through gaze selection and a controller button.

\subsubsection{Conditions.}
We used a within-subjects design with counterbalanced condition order and compared four strategies:

\begin{itemize}

\item Baseline: No cues were shown.

\item Singular Threshold: Cues were governed by the single temporal surfacing threshold identified in Sec.~\ref{sec:dcl}. We used a scaling factor to account for differences in the timescales of the maze and document auditing tasks. When the smoothed CO output exceeded this threshold in this condition only a peripheral message suggestion cue was surfaced.

\item Unscaled DCL: Cues followed the graded DCL policy described in Sec.~\ref{sec:dcl}, escalating from the peripheral message suggestion to the central glanceable cue. The temporal thresholds derived from the maze task were applied directly to the document-auditing task without adjustment for differences in task timescale.

\item Scaled DCL: Cues followed the same graded DCL policy, but the temporal thresholds were adjusted using the task-timescale scaling factor described in Sec.~\ref{sec:DCL_generalization}. This condition evaluated whether timescale adjustment improves the transfer of the existing DCL policy to the document-auditing task.
\end{itemize}

\subsubsection{Task-Timescale Calibration.}

\begin{figure}[t]
    \centering
    \includegraphics[width=0.65\linewidth]{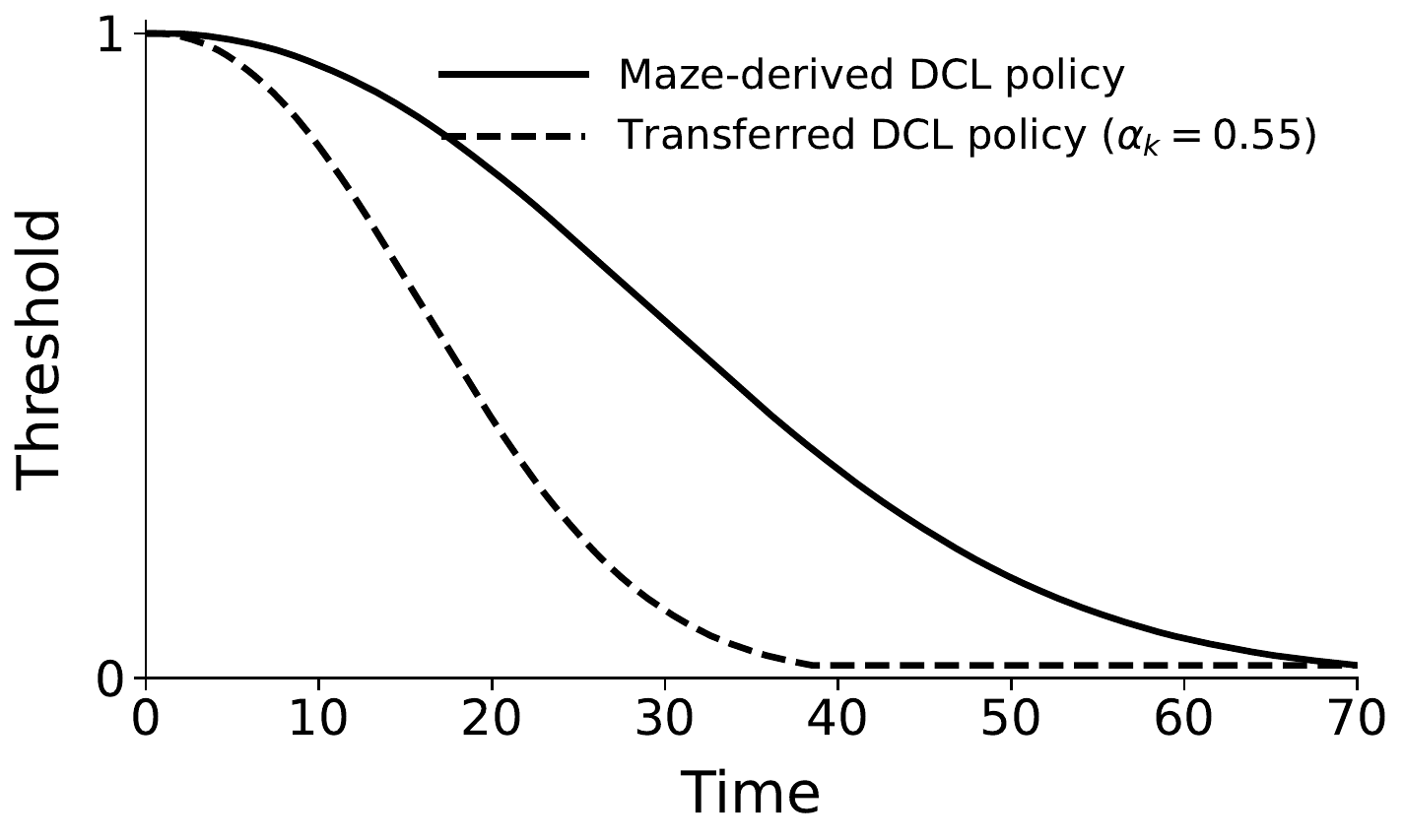}
    \caption{DCL temporal threshold transfer across tasks. The maze-derived behavioral thresholding policy is transferred to the document-auditing task by rescaling elapsed time with $\alpha_{k}=0.55$, horizontally compressing the original policy while preserving its shape.}
    \label{fig:dcl_policy_transfer}
\end{figure}

The behavioral threshold of DCL was originally calibrated using temporal features(time on task, time since session start) observed in the maze task. However, the document-auditing task duration differed from the maze tasks. Directly applying the original temporal policy could cause recommendations to surface systematically too early or too late. We therefore estimated an offline task-timescale scaling factor using unaided task duration. In a calibration study, we measured the time required to complete the document-auditing operations without support tools and compared this duration with the corresponding unaided task times from the maze workflow.

We performed the timescale calibration with six participants (4 M, 2 F; $\mu_{age}=25.7\pm3.2$ years). In each calibration task, participants audited 20 document entries without using a calculator. The mean time to audit each entry was $34\pm12.22$~s. The resulting scaling factor, $\alpha_k$, was approximately $0.55$. We then used this factor to compress the curve to fit a timeframe 55\% as long as the original time duration (Figure~\ref{fig:dcl_policy_transfer}).

\subsubsection{Participants and Setup.}
We conducted an IRB-approved study with 12 participants (8 M, 4F; $M_{age}=24\pm5.6$ years) using a Meta Quest Pro. Participants completed the document-auditing task in VR using the same headset calibration and gaze-validation procedure as in the preceding studies.

\subsubsection{Procedure.}
Participants first completed headset calibration, gaze validation, and a short practice audit to familiarize themselves with the documents, calculator, and interaction procedure. They were instructed to audit as many fields as possible within the allotted 8~min while maintaining accuracy. Participants then completed the document-auditing task under each of the four conditions in counterbalanced order. After each condition, they were asked to complete a questionnaire about the timing and salience of cues. Depending on the condition, cues were either absent, surfaced using a singular temporal threshold, or controlled by the graded DCL policy with either unscaled or task-timescale-scaled temporal thresholds. Cues did not require participants to use the calculator; they could continue the calculation mentally or invoke the calculator at any time. Furthermore, there were no constraints imposed on the usage of calculator. {Unlike the maze studies, we did not restrict calculator usage to better reflect real-world document-auditing workflows, where users can freely access tools while working under time constraints.} For graded conditions, the peripheral suggestion provided persistent low-salience support, whereas the central glanceable cue provided higher-salience support within the participant's field of view. After completing all conditions, participants ranked the conditions according to their overall preference.

\subsubsection{Measures.}
We measured task performance using the number of \textit{correctly audited fields}. We additionally measured \textit{auditing accuracy} as the proportion of evaluated fields that participants classified correctly.

 The \textit{calculator-use rate} was computed as the proportion of evaluated fields in which participants used the calculator to characterize the use of the available offloading functionality. As a secondary behavioral measure, we computed the \textit{mean duration of tool-use fields} as the mean auditing duration of fields in which the calculator was used. This measure captures the resulting duration of time spent auditing a field associated with calculator use rather than the latency to calculator invocation. The time on task is reset when a field is submitted.

 We measured \textit{cue-surfacing rate} and \textit{normalized cue exposure} to characterize the behavior and interface cost of each surfacing policy. Cue-surfacing rate was defined as the proportion of evaluated fields for which either a low-salience peripheral message or a high-salience glanceable cue was presented. Normalized cue exposure was computed as the combined duration of peripheral messages and glanceable cues divided by the total auditing time across evaluated fields. We additionally decomposed normalized exposure by salience level to examine exposure to the peripheral message and glanceable cue separately. Finally, participants ranked the four conditions according to their overall preference.

\subsection{Results}

\begin{figure*}[]
    \centering
    \includegraphics[width=\linewidth]{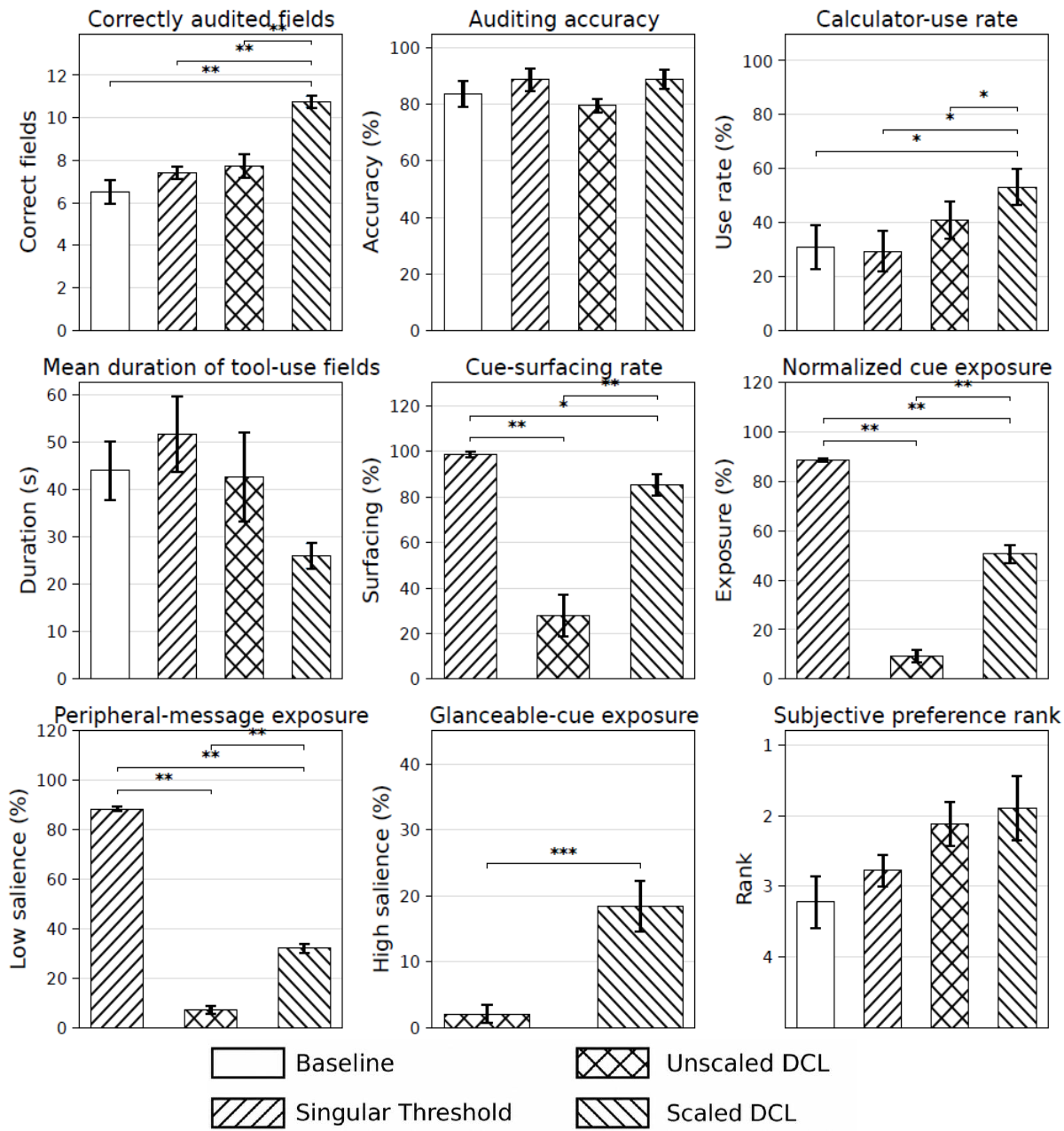}
    \caption{User Study~4 results comparing Baseline, Singular Threshold, Unscaled DCL, and Scaled DCL in the document-auditing task. Panels show correctly audited fields, auditing accuracy, calculator-use rate, mean duration of tool-use fields, cue-surfacing rate, normalized cue exposure, peripheral-message exposure, glanceable-cue exposure, and subjective preference rank. Bars show mean $\pm$ SEM. Brackets indicate significant Holm-corrected pairwise comparisons ($*p<.05$, $**p<.01$, $***p<.001$).}
    \label{fig:doc_audit_results}
\end{figure*}

We first assessed distributional assumptions using Shapiro-Wilk tests. The measures were not found to be normally distributed, so we used non-parametric analyses. We analyzed repeated-measures outcomes using Friedman tests and report Kendall's $W$ as the effect size. For significant omnibus tests, we conducted Holm-corrected exact Wilcoxon signed-rank tests for pairwise comparisons. Because Baseline did not surface cues, analyses of \emph{cue-surfacing rate} and \emph{normalized cue exposure} included only Singular Threshold, the Unscaled DCL, and the Scaled DCL. We compared \emph{glanceable-cue exposure} only between the two graded DCL conditions. We analyzed \emph{mean duration of tool-use fields} only for the eight participants who used the calculator at least once in all four conditions, as not all participants used the calculator in every condition. {All analyses included 12 participants, except for the analysis of tool-use-field duration ($N=8$).}

\subsubsection{Task Performance}
The omnibus Friedman test showed a significant difference in correctly audited fields across conditions, $\chi^2(3)=22.42$, $p<.001$, Kendall's $W=.62$. Participants correctly audited the most fields under the Scaled DCL ($10.75\pm0.97$), followed by the Unscaled DCL ($7.75\pm1.96$), the Singular Threshold ($7.42\pm1.00$), and Baseline ($6.50\pm1.93$). Holm-corrected pairwise tests showed that participants correctly audited significantly more fields under the Scaled DCL than under Baseline ($W=0$, $p_{\mathrm{Holm}}=.003$), the Singular Threshold ($W=0$, $p_{\mathrm{Holm}}=.003$), and the Unscaled DCL ($W=0$, $p_{\mathrm{Holm}}=.008$). No other pairwise comparison was significant.

\subsubsection{Auditing Accuracy}
The omnibus Friedman test did not show a significant difference in auditing accuracy across conditions, $\chi^2(3)=2.95$, $p=.400$, Kendall's $W=.08$. Mean accuracy was highest under the Scaled DCL ($89.0\pm11.6\%$), followed by the Singular Threshold ($88.7\pm13.4\%$), Baseline ($83.6\pm15.8\%$), and the Unscaled DCL ($79.7\pm8.4\%$). Thus, the greater number of correctly audited fields under the Scaled DCL was not accompanied by a significant difference in auditing accuracy.

\subsubsection{Calculator Use}
The omnibus Friedman test showed a significant difference in calculator-use rate across conditions, $\chi^2(3)=13.90$, $p=.003$, Kendall's $W=.39$. Mean calculator-use rate was highest under the Scaled DCL ($53.2\pm23.1\%$), followed by the Unscaled DCL ($40.9\pm23.8\%$), Baseline ($30.9\pm28.6\%$), and the Singular Threshold ($29.4\pm26.5\%$). Holm-corrected pairwise tests showed that calculator-use rate was significantly higher under the Scaled DCL than under Baseline ($W=3$, $p_{\mathrm{Holm}}=.039$), the Singular Threshold ($W=0$, $p_{\mathrm{Holm}}=.012$), and the Unscaled DCL ($W=0$, $p_{\mathrm{Holm}}=.039$). No other pairwise comparison was significant.

As a secondary analysis, we examined the mean duration of fields in which participants used the calculator. Because this measure was undefined when a participant did not use the calculator in a condition, the four-condition comparison included the eight participants who used the calculator at least once in every condition. {Given the reduced sample size ($N=8$), we treat the analysis of tool-use-field duration as exploratory.} Mean tool-use-field duration was shortest under the Scaled DCL ($26.03\pm7.65$\,s), followed by the Unscaled DCL ($42.74\pm26.40$\,s), Baseline ($44.10\pm17.49$\,s), and Singular Threshold ($51.78\pm22.44$\,s). The omnibus Friedman test showed a significant difference across conditions, $\chi^2(3)=8.55$, $p=.036$, Kendall's $W=.36$. However, no individual pairwise comparison remained significant after Holm correction (all $p_{\mathrm{Holm}}\geq.094$).

\subsubsection{Cue-Surfacing Rate}
The omnibus Friedman test showed a significant difference in cue-surfacing rate across the three adaptive conditions, $\chi^2(2)=21.26$, $p<.001$, Kendall's $W=.89$. Cue-surfacing rate was highest under the Singular Threshold ($98.8\pm4.1\%$), followed by the Scaled DCL ($85.4\pm15.8\%$) and the Unscaled DCL ($27.8\pm32.0\%$). The Scaled DCL surfaced cues significantly more often than the Unscaled DCL ($W=0$, $p_{\mathrm{Holm}}=.001$) and significantly less often than Singular Threshold ($W=1$, $p_{\mathrm{Holm}}=.031$). The Unscaled DCL also surfaced cues significantly less often than Singular Threshold ($W=0$, $p_{\mathrm{Holm}}=.001$). These results show that applying the original temporal policy without timescale adjustment produced substantially fewer cue-surfacing events, while scaling increased cue availability in the auditing task.

\subsubsection{Cue Exposure}

The omnibus Friedman test showed a significant difference in normalized cue exposure across the three adaptive conditions, $\chi^2(2)=24.00$, $p<.001$, Kendall's $W=1.00$. Normalized cue exposure was highest under the Singular Threshold ($88.4\pm2.7\%$), followed by the Scaled DCL ($50.6\pm12.5\%$) and the Unscaled DCL ($9.3\pm8.5\%$). All three pairwise comparisons were significant after Holm correction (all $W=0$, $p_{\mathrm{Holm}}=.001$). The Scaled DCL therefore increased cue exposure relative to the Unscaled DCL while requiring significantly less exposure than Singular Threshold.

We next decomposed exposure by cue salience. The omnibus Friedman test showed a significant difference in peripheral-message exposure across the three adaptive conditions, $\chi^2(2)=24.00$, $p<.001$, Kendall's $W=1.00$. Peripheral-message exposure was highest under the Singular Threshold ($88.4\pm2.7\%$), followed by the Scaled DCL ($32.2\pm6.3\%$) and the Unscaled DCL ($7.3\pm5.4\%$). All pairwise comparisons remained significant after Holm correction (all $W=0$, $p_{\mathrm{Holm}}=.001$). Glanceable-cue exposure was also significantly higher under the Scaled DCL ($18.4\pm13.3\%$) than under the Unscaled DCL ($2.1\pm4.6\%$; $W=0$, $p<.001$). Together, these results show that timescale scaling increased both peripheral-message surfacing and progression to the higher-salience glanceable cue.

\subsubsection{Subjective Rank}
The omnibus Friedman test showed a significant difference in subjective rank across conditions, $\chi^2(3)=10.30$, $p=.016$, Kendall's $W=.29$, where lower values indicate greater preference. The Scaled DCL received the most favorable mean rank ($1.67\pm1.23$), followed by the Unscaled DCL ($2.25\pm0.97$), Singular Threshold ($2.83\pm0.58$), and Baseline ($3.25\pm1.06$). However, no individual pairwise comparison remained significant after Holm correction (all $p_{\mathrm{Holm}}\geq.205$).

\subsection{Conclusion}
Study~4 provides evidence that the DCL's temporal policy can be adapted across tasks by adjusting the timescale of its temporal surfacing threshold. The Unscaled DCL surfaced cues infrequently and rarely progressed to the glanceable cue because the auditing task unfolded over a considerably shorter timescale than the maze task. The Scaled DCL significantly increased cue-surfacing rate and both peripheral-message and glanceable-cue exposure relative to the Unscaled DCL, while maintaining significantly lower overall exposure than the Singular Threshold. These comparisons suggest that temporal scaling can restore the responsiveness of the DCL's graded surfacing policy without increasing cue exposure to the level of a simpler single-threshold policy. Participants also correctly audited significantly more fields under the Scaled DCL than under the Baseline and the Singular Threshold, without a significant difference in auditing accuracy. {Calculator use was significantly higher under the Scaled DCL than under all other conditions. Mean tool-use-field duration was shortest under the Scaled DCL, although no pairwise comparison reached 
statistical significance.} Together, these findings suggest that timescale scaling can preserve the functional behavior of the DCL's graded cue-surfacing policy in a task with a different temporal structure and support its use as a component of broader adaptive XR interfaces.

\section{Discussion}
\label{sec:discussion}
{We first discuss results across all of our studies to clarify the contributions of individual components of the DCL. We then discuss the implications of our findings, outline the limitations of our work, and identify avenues for future research.}

\subsection{Implications}

\begin{table}[t]
    \centering
    \caption{{
    Component-wise analysis of the DCL. Values 
represent percentage changes in condition means relative 
to the corresponding reference condition: the Full DCL 
(User Study~2), DCL (Selected, C3; User Study~3), and 
the Scaled DCL (User Study~4). Static Time corresponds 
to the selected elapsed-time-based condition (C1) in 
User Study~3. Task performance represents doors opened 
in the maze or correctly audited fields in document 
auditing. Cue exposure represents exposure duration 
in User Studies~2 and~3 and normalized exposure in 
User Study~4. Negative task performance and acceptance 
values and positive time-to-tool-use values indicate 
worse outcomes. Positive and negative exposure values 
indicate increased and decreased exposure, respectively. 
An em dash indicates an unreported outcome, and 
$-100\%^{*}$ indicates the absence of a central cue.}}
    \label{tab:components}
    \begin{tabular}{llccccc}
        \toprule
        \shortstack{Component\\removed}
        & Condition (Study\,\#)
        & \shortstack{Task\\performance}
        & \shortstack{Time to\\tool use}
        & \shortstack{Cue\\acceptance}
        & \shortstack{Exposure\\(Peripheral)}
        & \shortstack{Exposure\\(Central)} \\
        \midrule

        CO evidence
        & Static Time (3)
        & $-35\%$ & --- & --- & $+15\%$ & $-56\%$ \\

        Temporal thresholding
        & Static Threshold (2)
        & $-14\%$ & $+32\%$ & $-11\%$ & $+38\%$ & $+26\%$ \\

        Graded surfacing
        & Singular Threshold (2)
        & $-18\%$ & $+77\%$ & $-14\%$ & $+554\%$ & $-100\%^{*}$ \\

        Temporal scaling
        & Unscaled DCL (4)
        & $-28\%$ & --- & --- & $-77\%$ & $-89\%$ \\

        \bottomrule
    \end{tabular}
\end{table}

\subsubsection{{Contribution of DCL Components.}}
\label{sec:discussion_components}
{
The DCL aims to improve task performance through timely 
assistance while minimizing unnecessary cue exposure.
Analysis across our studies (Table~\ref{tab:components}) shows 
that removing individual components reduced mean task 
performance by 14--35\%, but produced different patterns 
of tool usage and cue exposure.
Removing CO evidence reduced the number of cue-associated 
tool uses by 71\%.
Removing temporal thresholding or graded surfacing increased 
peripheral-cue exposure and delayed tool use, whereas removing 
temporal scaling limited opportunities for assistance.
Although our studies do not examine all component combinations 
or isolate their interaction effects, and some conditions 
differ in their base thresholds, these findings support 
integrating behavioral evidence, temporal thresholding, 
and graded surfacing to regulate assistance timing and 
salience.
}

\subsubsection{Cognitive Offloading as a Behavioral Signal for Cue Timing.} 
Knowing what assistance is relevant does not necessarily indicate when to surface it. In User Study~1, Activity Recognition repeatedly surfaced task-relevant cues, yet participants acted on them less often than on CO-driven cues. One participant noted that Activity Recognition ``produced the icon too early'' because they still wanted to solve the problem themselves. User Study~3 further demonstrated the value of CO evidence, improving task performance by 53\% and increasing cue-associated tool usage relative to elapsed-time-based cueing matched to the selected thresholds. Assistance relevance, cognitive demand, and the propensity to offload characterize different aspects of an interaction. Users may experience high cognitive demand while preferring to continue unaided or offload a relatively simple task to improve efficiency. Although CO does not necessarily indicate a need for assistance, it provides behavioral evidence about the user's evolving propensity to use external support. Proactive interfaces could therefore leverage CO alongside task context and cognitive-state estimates to align assistance with the user's evolving strategy, progressively increasing cue salience as behavioral evidence strengthens.

\subsubsection{Behavioral Evidence is Temporally Contextual.}
The same level of CO evidence can have different implications at different points in a task. Early in a task, users may still be developing or testing an unaided strategy, whereas withholding assistance later may delay task completion. The DCL accounts for this progression by gradually relaxing its evidence requirements. In User Study~2, compared with the Static Threshold, the Full DCL reduced mean time-to-tool use by 24\% and peripheral-cue exposure by 28\%, while increasing cue acceptance from 77\% to 87\%. These findings suggest that facilitating timely assistance does not necessarily require prolonged cue visibility. More broadly, the evidence required to predict a behavior need not be the same as the evidence required to justify an intervention. While predictive models estimate user behavior, interface control policies must also account for the evolving costs and benefits of acting on these predictions. Separating behavioral inference from intervention control allows proactive interfaces to adapt their responses to task progression without retraining the underlying model.

\subsubsection{Graded Surfacing as Progressive Salience.}
Determining when to provide assistance does not necessarily 
establish how prominently to present it.
Peripheral cues can preserve task flow but may go unnoticed, whereas central cues increase noticeability at a potentially 
higher attentional cost.
The DCL addresses this trade-off through progressive escalation.
In User Study~2, one participant noted that 
``escalation reminded me to use the tool.''
However, more permissive thresholds in User Study~3 increased 
mean cue exposure without corresponding performance gains.
These findings motivate selective escalation rather than 
prolonged cue visibility.
Proactive and mixed-initiative interfaces could therefore 
treat salience as a control variable rather than make a 
binary choice between surfacing assistance and remaining 
silent~\cite{horvitz1999principles,matthews2007defining,ghosh2018notifivr}.
This principle could extend to adaptations that vary 
prominence, persistence, placement, or modality. {However, cue exposure characterizes the duration of visual interventions rather than their interruption costs. Future work should directly examine attentional shifts, task resumption, and perceived disruption.}

\subsubsection{{Portability of the DCL Across Workflows.}}
In the maze task, the Full DCL improved task performance 
over Baseline by 50.0\%. Using shared surfacing thresholds, 
performance improved by 30.6\% for arithmetic 
($3.10 \pm 0.90$ to $4.05 \pm 1.10$) and 77.3\% for 
cipher decoding ($2.20 \pm 1.50$ to $3.90 \pm 0.60$).
In document auditing, temporal scaling improved performance 
by 65.4\% over Baseline and 38.7\% over the Unscaled DCL, 
while maintaining lower normalized cue exposure than the 
Singular Threshold (50.6\% vs. 88.4\%).
These findings suggest that the DCL can transfer across 
workflows that share cognitive operations and tools by 
adjusting how quickly its thresholds relax without changing 
the underlying control policy.
However, the different performance gains across arithmetic and cipher decoding motivate further investigation of whether tasks with different cognitive demands, tool-access costs, and interruption costs require calibration beyond temporal scaling.

\subsection{Limitations}
\label{sec:limitations}

\subsubsection{{Generalizability of the CO Model.}}
{
We evaluated the CO model across arithmetic, cipher decoding, 
and document auditing using Baseline data, where participants 
could access tools manually without receiving proactive cues.
The model achieved F1 scores of $0.77 \pm 0.11$, 
$0.79 \pm 0.09$, and $0.71 \pm 0.07$, respectively.
Using fixed surfacing thresholds without temporal modulation, 
the median peripheral and central lead times were 20/13~s 
for arithmetic, 17/7~s for cipher decoding, and 13/5~s 
for document auditing.
Despite comparable F1 scores for arithmetic and cipher 
decoding, lead times and performance gains under the 
Full DCL differed across tasks.
Conversely, temporal scaling improved performance in 
document auditing despite lower F1 scores.
These findings suggest that model generalizability alone 
does not ensure policy portability.
Transferring the DCL may require task-specific calibration 
of surfacing thresholds and, for substantially different 
cognitive operations, retraining of the CO model.
}

\subsubsection{Participant Sample and Generalizability.}
{Our studies involved relatively small participant samples due to recruitment feasibility and the time constraints of conducting multiple studies. Participants were primarily drawn from a young university population, with approximately 40\% identifying as Asian. Users of different ages, demographic and cultural backgrounds, and XR experience may differ in their tool-use strategies and tolerance for proactive cues. Larger and more diverse samples are needed to establish whether temporal calibration and graded surfacing should adapt to individual users.}

\subsubsection{Scope of Cross-Task Validation.}
{User Study~4 examined the portability of the DCL from the maze to a document-auditing workflow.
Although these workflows differ in structure and timescale, 
they share one cognitive operation (arithmetic) and one support tool (the calculator). We implemented document auditing in VR to standardize document presentation and avoid variability introduced by physical 
documents and XR, such as registration and viewing conditions. Thus, our results support portability across the studied workflows rather than generalization across arbitrary cognitive operations, larger tool sets, or physical-document XR settings.}

\subsubsection{Scope of the DCL and Its Evaluation.}
{The DCL assumes a closed-world workflow with known activities and candidate tools or interface actions, as in guided assembly, maintenance, and procedural 
inspection~\cite{palmarini2018systematic,gattullo2022what}.
Our component-oriented evaluations focus on cue control rather than end-to-end proactive assistance.
Comparisons with complete assistants would conflate cue control with upstream capabilities such as scene understanding, task recognition, goal inference, and planning. Less structured workflows may involve previously unseen activities and dynamically changing goals or candidate  actions~\cite{horvitz1999principles,carberry2001techniques,geng2021recent}. Future work should integrate the DCL with assistance-generating systems that determine what assistance is relevant, while the DCL regulates whether, when, and how prominently to present it.
Such evaluations could establish whether the DCL retains its benefits when assistance is generated dynamically.}

\subsection{Future Work}
\label{sec:future_work}


\subsubsection{{Task-Aware Temporal Modulation.}}
{
Time on task informs both CO prediction and threshold modulation. However, prior Transformer ablations on \emph{VRMazeTools} showed that using temporal features alone reduced F1 from 0.83 to 0.51, whereas removing temporal features reduced F1 to 0.78~\cite{narkar2026vrmazetoolusage}.
User Study~3 further demonstrated that incorporating CO evidence improved task performance and cue-associated tool usage compared with elapsed-time-based cueing.
Nevertheless, temporal features and threshold relaxation may reinforce each other, producing unnecessary cues during sustained concentration.
Such cues may remind users of available tools, while the decision to accept assistance remains with the user.
Our current temporal policy also assumes continuous engagement with a single task.
In multitasking scenarios, elapsed time since task onset may not reflect actual engagement, particularly when users suspend and resume tasks.
Future work could infer the active task and maintain task-specific engagement timers that pause and resume with task transitions to drive threshold modulation.
}

\subsubsection{Richer Behavioral and Cognitive Evidence.}
{The DCL uses CO to estimate the likelihood of tool use, rather 
than the underlying reason for seeking assistance.
Offloading decisions can depend on cognitive demand, 
metacognitive confidence, perceived effort, tool costs, 
and individual 
strategies~\cite{risko2016cognitive,weis2019problem}.
Future work could combine additional cognitive and 
metacognitive evidence with behavioral signals and task 
context~\cite{fleming2014measure}.
For example, uncertainty could motivate verification or 
additional information, whereas elevated cognitive demand 
could motivate interface simplification~\cite{baptista2021joint, desender2018subjective}.
This could extend the DCL beyond tool-related cues to regulate 
a broader range of state-appropriate adaptations.}


\subsubsection{Broader Multimodal Sensing for XR Workflows.}
{Our evaluations primarily rely on gaze as behavioral evidence. In physically interactive XR workflows, gaze alone may not capture all interactions relevant to cue control. For example, XR maintenance may require users to manipulate physical components, inspect virtual overlays, and consult digital tools. Hand interactions and head- or body-motion data could complement 
gaze, helping the DCL regulate assistance as users transition between physical actions and virtual information.
Future work should examine the utility of multimodal evidence under greater interaction and environmental variability resulting from mixed XR interactions.}

\subsubsection{Integration with Assistance-Generating Systems.}
The present studies evaluate the DCL using known task-relevant tools and corresponding cues so that the effects of behavioral conditioning, temporal calibration, and graded surfacing can be isolated. A direct next step is to integrate the DCL with systems that independently generate candidate assistance, including task-recognition, planning, or agentic components. Such an architecture would separate two complementary decisions which are an upstream component determines \emph{what} tool, action, or other assistance may be relevant, while the DCL determines \emph{whether}, \emph{when}, and \emph{how saliently} the corresponding cue should be surfaced. This separation may become increasingly important as intelligent systems generate larger sets of plausible actions, making control over their presentation as important as assistance generation itself. Future evaluations could examine whether the DCL reduces unnecessary or poorly timed cues while preserving useful assistance when candidate actions are produced dynamically.

\section{Conclusion}
\label{sec:conclusion}
{We introduced the \emph{Decision Control Layer} (DCL), a control policy that uses behavioral evidence to regulate the timing and salience of proactive visual cues in XR. Across four VR user studies, we evaluated its constituent components. User Study~1 established the utility of CO-based cue timing beyond activity recognition alone. User Study~2 demonstrated the benefits of combining temporal thresholding with graded surfacing for task performance, cue uptake, and peripheral cue exposure. User Study~3 demonstrated the value of CO evidence beyond elapsed-time-based cueing and examined the effects of more permissive thresholds. User Study~4 demonstrated the portability of the DCL to document auditing through temporal recalibration. Together, these findings suggest that proactive assistance requires not only identifying \emph{what} support is relevant but also determining \emph{when} and \emph{how saliently} to surface it. The DCL provides a foundation for explicitly controlling these decisions in future proactive XR systems.}

\bibliographystyle{ACM-Reference-Format}
\bibliography{citations}
\end{document}